\documentclass[12pt]{iopart}
\usepackage{iopams}
\expandafter\let\csname equation*\endcsname\relax
\expandafter\let\csname endequation*\endcsname\relax
\usepackage{graphicx}
\usepackage{times}

\newcommand{\qqq}{\end{document}}
\DeclareMathAlphabet{\mathcal}{OMS}{cmsy}{m}{n}
\usepackage{xcolor}

\usepackage{bbding}
\usepackage{mathrsfs}
\usepackage[normalem]{ulem}
\usepackage{braket}
\usepackage[protrusion=true,expansion=true]{microtype}
\usepackage{cite}
\usepackage{dsfont}
\usepackage{centernot}
\usepackage{color,amsthm,amsmath,amsxtra,amsfonts,dsfont,graphicx,bm}
\usepackage[colorlinks=true,linkcolor=blue, citecolor=blue, urlcolor=blue, bookmarks]{hyperref}
\usepackage{graphicx}
\usepackage{braket}
\usepackage{multirow}
\usepackage{comment}
\usepackage{makecell}

\newcommand{\mc}[1]{\mathcal{#1}}
\newcommand{\de}{\partial}
\newcommand{\be}{\begin{equation}}
\newcommand{\ee}{\end{equation}}
\newcommand{\bea}{\begin{eqnarray}}
\newcommand{\eea}{\end{eqnarray}} 
\newcommand{\bse}{\begin{subequations}}
\newcommand{\ese}{\end{subequations}}
\newcommand{\id}{\bm{1}}

\newcommand{\ir}{\mathrm{i}}
\newcommand{\dd}{\mathrm{d}}
\newcommand{\eE}{\mathrm{e}}

\numberwithin{equation}{section}
\definecolor{ceruleanblue}{rgb}{0.16, 0.32, 0.75}

\begin{document}
\date{\today}


\title{Out-of-equilibrium entanglement Hamiltonian for free fermions  {with self-similar dynamics}
}

\author{Riccarda Bonsignori~$^{1,2,\dagger}$, \ Viktor Eisler~$^{3,\ddagger}$, \ Stefano Scopa~$^{4,5~*}$}

\address{\footnotesize$^1$~Department of Theoretical Physics, Institute of Physics, Budapest University of Technology and Economics, Műegyetem rkp. 3., H-1111 Budapest, Hungary.\\[4pt]
$^2$~HUN-REN-BME Quantum Error Correcting Codes and Non-equilibrium Phases Research Group, Budapest University of Technology and Economics, Műegyetem rkp. 3., H-1111 Budapest, Hungary.\\[4pt]
$^3$~Institute of Physics, University of Graz, Universit\"atsplatz 5, 8010 Graz, Austria.\\[4pt]
$^4$~Laboratoire de Physique de l’\'Ecole Normale Superieure, CNRS, ENS \& Universit\'e PSL,
Sorbonne Universit\'e, Universit\'e Paris Cit\'e, 75005 Paris, France.\\[4pt]
$^5$~Department of Mathematics, King's College London, Strand WC2R 2LS, United Kingdom.\\[4pt]
$^\dagger$~\href{mailto:riccarda.bonsignori@edu.bme.hu}{riccarda.bonsignori@edu.bme.hu};\; 
$^\ddagger$~\href{mailto:viktor.eisler@uni-graz.at}{viktor.eisler@uni-graz.at};\; 
$^*$~\href{mailto:stefano.scopa@kcl.ac.uk}{stefano.scopa@kcl.ac.uk}
}

\begin{abstract}
We study the entanglement Hamiltonian of a class of one-dimensional hard-core particle systems exhibiting self-similar dynamics under time-dependent external potentials. Our main example is a free-fermion chain subject to a driven linear potential, featuring an interface region with a time-dependent width. In this setting, the two-point correlations retain their equilibrium form only up to a unitary transformation, which nevertheless modifies the entanglement Hamiltonian. In the hydrodynamic scaling limit, this is due to a nontrivial drift of the Fermi points. Using a low-energy description in terms of Dirac fermions in curved spacetime, we show that, despite this drift, the continuum limit of the entanglement Hamiltonian retains a Bisognano--Wichmann form in terms of the comoving energy density. On the lattice, we further show that the entanglement Hamiltonian commutes exactly with a tridiagonal operator, obtained by a linear deformation of a dynamical invariant. Finally, we discuss the analogous construction for a Tonks–Girardeau gas in a time-dependent harmonic trap, thus extending the equilibrium setup to arbitrary driving protocols.

\end{abstract}

\maketitle
\pagestyle{plain}
\tableofcontents
\clearpage
\pagestyle{headings}

\section{Introduction}\label{sec:intro}
The entanglement Hamiltonian (EH) $\hat{\mc H}_A$, defined through the reduced density matrix as $\hat\rho_A\propto \eE^{-\hat{\mc H}_A}$, provides a characterization of the quantum correlations between a subsystem $A$ and its complement~\cite{DEFV-22}. By construction, it contains complete information about the reduced quantum state, going beyond what can be extracted from entanglement entropies alone. This makes its calculation particularly interesting, also from an experimental perspective. In fact, while the reduced density matrix can, in principle, be reconstructed through quantum-state tomography, the cost of this procedure generally grows exponentially with the subsystem size. On the other hand, the EH often admits a simple local or quasi-local structure, which can be exploited to develop more efficient reconstruction protocols. Some proposals based on the quantum simulation and spectroscopy of EHs have been put forward~\cite{DVZ-18}, and have been experimentally demonstrated in quantum simulators~\cite{KVEVZ-21,Joshi-23}.

The emergence of a local EH is best understood in relativistic field theories through the Bisognano--Wichmann theorem~\cite{BW-75,BW-76}, which identifies the modular Hamiltonian of a half-space with the generator of Lorentz boosts. In one-dimensional critical systems, conformal field theory (CFT) allows this construction to be extended to different subsystem geometries~\cite{CT-16}. Similar approaches have also been developed for inhomogeneous systems, whose low-energy excitations can often be described by a field theory in curved spacetime~\cite{DSVC-17,TRLS-18,BE-24}. However, even in free-fermion systems, where the reduced state is Gaussian, the corresponding lattice EH is generally non-local and contains hopping amplitudes of arbitrary range. Recovering the local continuum prediction thus requires taking into account these longer-range contributions~\cite{ETP-19}.

The study of the EH away from equilibrium is more involved. Recently, analytical results have been obtained for free-fermion systems following global quantum quenches, extending the quasiparticle picture of entanglement dynamics to the EH in the ballistic scaling limit~\cite{RRC-25,TRC-25}. Contrary to the local CFT prediction \cite{CT-16}, the lattice EH after a global quench is generally non-local. For local quenches, instead, a local expression for the EH is recovered in the continuum limit~\cite{BE-26}. An intermediate scenario is that of bipartite protocols, for instance the melting of an initial domain-wall configuration where a conformal mapping of the low-energy excitations leads again to a local expression for the EH~\cite{RSC-22}. All these nonequilibrium cases shares an evolution governed by a time-independent Hamiltonian. Hence, one would like to understand whether similar results can be obtained in the presence of time-dependent external potentials.

A step forward in this challenging task is to focus on a particular class of free-fermion models exhibiting self-similar dynamics, for which an analytical description is still possible despite the external driving. In this manuscript, we consider two concrete examples: the driven gradient chain, namely a free-fermion hopping chain subject to a time-dependent linear potential, which constitutes the main part of our analysis, and the Tonks--Girardeau gas in a time-dependent harmonic trap. In both models, the time evolution of the single-particle wavefunctions is known exactly; see, e.g., Refs.~\cite{MinguzziGangardt2005,Vicari-12,SK-17,SUK-18,RBD-19} for the Tonks--Girardeau gas and Refs.~\cite{EIP-09,EB-17,CVCG-23,EBS-26} for the driven gradient chain. A common feature is that the time-dependent two-point correlation function can be related to that of the equilibrium problem at a rescaled characteristic length $\ell(t)$, up to a non-trivial phase transformation. Such self-similar dynamics allows us to analytically construct isothermal coordinates that map the correlated region onto a conformally flat geometry~\cite{ADSV-16,RBD-19,RSC-22}. We thus show that the low-energy fluctuations admit a CFT description in isothermal coordinates, from which we derive a local expression for the EH in the hydrodynamic limit. Although we focus on these two examples, the same construction can be extended to other free-fermion models exhibiting self-similar dynamics.

A further aspect of our analysis concerns the existence of an operator that commutes exactly with the lattice EH. Such operators have been identified for homogeneous free-fermion chains~\cite{Peschel-04,EP-13,EP-17}, and later extended to inhomogeneous systems~\cite{CNV-19,BE-24,BBEPV-25}. We show that the driven gradient chain admits an analogous tridiagonal commuting operator at arbitrary times, given by a Bisognano--Wichmann deformation of a dynamical invariant, rather than of the instantaneous Hamiltonian. An analogous construction with a commuting differential operator applies to the trapped Tonks--Girardeau gas. In both cases, the continuum limit of these operators reproduces the CFT prediction for the EH.\\

\emph{Outline.}~---~The paper is organized as follows. In Sec.~\ref{sec:gradient}, we introduce the driven gradient chain and recall the exact result for its time-dependent correlation matrix. In Sec.~\ref{sec:hydro}, we develop the hydrodynamic and low-energy descriptions of the model and construct the associated isothermal coordinates. These provide the starting point for the CFT derivation of the EH in Sec.~\ref{sec:cft}, based on a conformal mapping to the annulus. In Sec.~\ref{sec:commuting}, we construct a dynamical invariant on the lattice, and relate it to an exact tridiagonal operator commuting with the EH. In Sec.~\ref{sec:numerics}, we investigate how the continuum prediction emerges from the non-local lattice EH and compare our analytical results with exact numerical data. We extend the construction to a Tonks–Girardeau gas in a time-dependent harmonic trap in Sec.~\ref{sec:trap}. Finally, we summarize our results and conclude in Sec.~\ref{sec:discussion}.

\section{Driven gradient chain}\label{sec:gradient}
\subsection{Model and exact dynamics}\label{sec:model}

We consider a system of free fermions hopping on an infinite one-dimensional lattice in the presence of a time-dependent linear potential, with Hamiltonian 
\be\label{eq:Ht}
\hat H(t)=-\frac12\sum_{n\in\mathbb Z}(\hat c_n^\dagger \hat c_{n+1}+\mathrm{h.c.})
+\frac{1}{\xi(t)}\sum_{n\in\mathbb Z}\left(n-\frac12\right)\hat c_n^\dagger \hat c_n.
\ee
Here, $\hat c_n^{\dagger}$ and $\hat c_n$ denote the fermionic creation and annihilation operators satisfying the standard canonical anticommutation relations $\{\hat c_m, \hat c_n^{\dagger}\} = \delta_{mn}$. The function $\xi(t)$ is an arbitrary, time-dependent parameter that dictates the slope of the linear potential. The lattice sites are indexed by integers, with spatial coordinates $x_n=n-1/2$ in lattice spacing units.\\

For $t<0$, we assume that the initial state is the ground state of $\hat H(0)$ with interface length $\xi_0>0$. For a constant gradient $\xi_0$, the stationary single-particle Schrödinger equation is
\be
-\frac{\Phi_k(n+1) + \Phi_k(n-1)}{2} + \frac{n - 1/2}{\xi_0}\Phi_k(n) = \omega_k \Phi_k(n).
\ee
For the infinite system, the single-particle eigenstates $\Phi_k(n)$ are the stationary Wannier-Stark states. The normalized wavefunctions and associated energies $\omega_k$ take the form~\cite{Smith1971, MSaitoh1973}
\be\label{eq:Wannier}
\Phi_k(n)=J_{n-k}(\xi_0),\qquad \omega_k=\frac{k-1/2}{\xi_0},\qquad k\in\mathbb Z.
\ee
where $J_m(x)$ denotes the Bessel function of the first kind, and the integer index $k$ labels the localization center of the orbital along the chain. Filling the modes $k\leq0$ leads to the ground-state correlation matrix~\cite{EIP-09}
\be\label{eq:Ceq}
C_{mn}^{\rm eq}[\xi_0]=\langle \hat c_m^\dagger \hat c_n\rangle
=\sum_{r=0}^\infty J_{m+r}(\xi_0)J_{n+r}(\xi_0).
\ee
Thus, the gradient creates a correlated interface separating a filled region on the left from an empty region on the right. This region extends over $|x|\lesssim\xi_0$ in the large-$\xi_0$ limit.

For $t>0$, the time-dependent single-particle Schr\"odinger equation associated with \eqref{eq:Ht},
\begin{align}
\label{eq:Schrod}
&\ir \partial_t \Phi_k(n,t)=-\frac{\Phi_k(n+1,t)+\Phi_k(n-1,t)}{2}+ \frac{n-1/2}{\xi(t)}\Phi_k(n,t);\nonumber\\
& \Phi_k(n, t<0)=\Phi_k(n),
\end{align}
 admits the exact solution \cite{EBS-26}
\be\label{eq:psi}
\Phi_k(n,t)=\exp\left[\ir(n-k)\theta(t)-\ir\left(k-\frac12\right)\varphi(t)\right]J_{n-k}[\ell(t)],
\ee
where $\varphi(t)=\int_0^t\dd s/\xi(s)$, and $\ell(t<0)=\xi_0$, $\theta(t<0)=0$. The interface width $\ell(t)$ and the phase $\theta(t)$ satisfy
\be\label{eq:elltheta}
\dot\ell(t)=\sin\theta(t),\qquad
\dot\theta(t)=\frac{\cos\theta(t)}{\ell(t)}-\frac{1}{\xi(t)}.
\ee
For an arbitrary protocol these equations can be solved explicitly by introducing $u=\ell\cos\theta$ and $v=\ell\sin\theta$~\cite{EBS-26}
\begin{align}\label{eq:uv}
u(t)&=\xi_0\cos\varphi(t)+\int_0^t\dd s\,\sin[\varphi(t)-\varphi(s)],\\
v(t)&=-\xi_0\sin\varphi(t)+\int_0^t\dd s\,\cos[\varphi(t)-\varphi(s)],
\end{align}
yielding
\be
\ell(t)=\sqrt{u^2(t)+v^2(t)}, \quad \theta(t)=\text{arg}(u(t)+\ir v(t)).
\ee
Some special limits are useful in the following.  For the switch-off protocol where $\xi(t>0)\to\infty$, one has $\ell(t)=\sqrt{\xi_0^2+t^2}$ and $\theta(t)=\arctan(t/\xi_0)$~\cite{EIP-09}. The domain-wall melting problem is recovered in the further limit $\xi_0\to0$, yielding $\ell(t)\to t$ and $\theta(t)\to\pi/2$.\\

The self-similar structure of eq.~\eqref{eq:psi} directly determines the time-dependent correlation matrix~\cite{EBS-26}
\be\label{eq:Cdriven}
C_{mn}(t)=\langle \hat c_m^\dagger(t)\hat c_n(t)\rangle =\eE^{\ir(n-m)\theta(t)}C_{mn}^{\rm eq}[\ell(t)].
\ee
This identity is exact on the infinite lattice. It also allows the EH to be determined from the equilibrium problem, using Gaussian state manipulations~\cite{Pes-03}. Indeed, writing the reduced density matrix of a subsystem $A\subset \mathbb{Z}$ as
\be\label{eq:EHgauss}
\hat\rho_A(t)\propto \exp[-\hat{\mc H}_A(t)],\qquad \hat{\mc H}_A(t)=\sum_{m,n\in A}\hat c_m^\dagger  {\mathsf{H}}_{mn}(t) \hat c_n,
\ee
it follows that 
\be\label{eq:EHmatrix}
 {\mathsf{H}}_A^{\rm T}=\log\!\left(C_A^{-1}-\id\right)
\ee
in our convention for the two-point correlation matrix in~\eqref{eq:Cdriven}. Hereafter, we denote the restriction of a matrix $M$ to the subsystem $A$ by $M_A\equiv (M_{mn})_{m,n\in A}$. Writing $D_{mn}(t)=\eE^{\ir m\theta(t)}\delta_{mn}$, eq.~\eqref{eq:Cdriven} becomes 
\be
C_A(t)=D^\dagger_A {(t)} \ C_A^{\rm eq}[\ell(t)]\ D_A {(t)},
\ee
and therefore
\be\label{eq:EHcovariance}
 {\mathsf{H}}_A(t)=D_A(t)\  {\mathsf{H}}_A^{\rm eq}[\ell(t)]\ D_A^\dagger(t),\qquad
 {\mathsf{H}}_{m,m+r}(t)=\eE^{-\ir r\theta(t)} {\mathsf{H}}_{m,m+r}^{\rm eq}[\ell(t)].
\ee
This relation is exact and holds before taking any continuum limit. In contrast, the locality of the EH emerges only in the low-energy scaling description considered below.
\section{Hydrodynamics and low-energy theory}\label{sec:hydro}
In order to study the entanglement properties of the model, we adopt a hydrodynamic description valid for $\xi_0\gg 1$ i.e., when the interface width is much larger than the lattice spacing.
In this limit, the lattice position $x_n$ is replaced by a continuous position variable $x \in \mathbb{R}$, and the index $k$ by the momentum in the first Brillouin zone $p \in[-\pi,\pi)$. \\
The associated macrostate can be described in terms of the fermionic occupation $0\leq n_p(x,t)\leq 1$, which encodes the probability of finding a fermionic mode with momentum $p$ at position $x$ and time $t$. Denoting the external force as $F(t)=1/\xi(t)$, the Euler equation following from the local energy dispersion $\varepsilon(p,x,t)=-\cos p+F(t)x$ reads~\cite{SKCD-21,SK-23,Essler-23,EBS-26}
\be\label{eq:hydro}
\partial_t n_p+\sin p\,\partial_x n_p=F(t)\,\partial_p n_p.
\ee
The initial state is characterized by a single occupied interval in momentum space, bounded by two Fermi points $p_\pm(x,t<0)$. Their evolution is given by
\be\label{eq:hydroedge}
(\partial_t+\sin p_\pm\,\partial_x)p_\pm=-F(t),
\ee
with solution, inside the interface~\cite{EBS-26}
\be\label{eq:fermi}
p_\pm(x,t)=\theta(t)\pm q(x,t),\qquad q(x,t)=\arccos\frac{x}{\ell(t)},\qquad |x|<\ell(t).
\ee
Outside the interface the occupied region is either full or empty. This solution yields asymptotic results e.g. for the particle density $n(x,t)=q(x,t)/\pi$ and current $j(x,t)=\sin\theta(t)\sin q(x,t)/\pi$, as discussed in Ref.~ \cite{EBS-26}. The two chiral velocities are
\be\label{eq:vpm}
v_\pm(x,t)=\sin p_\pm(x,t) =v_{\rm d}(x,t)\pm v_{\rm r}(x,t),
\ee
where we introduced the  drift and relative parts
\be\label{eq:vdvr}
 v_{\rm d}(x,t)=\sin\theta(t)\cos q(x,t),\quad v_{\rm r}(x,t)=\cos\theta(t)\sin q(x,t).
\ee

\subsection{Low-energy effective field theory}
The hydrodynamic description above determines the evolution of the local Fermi seas and, consequently, the large-scale profiles of particle density and current. However, it does not account for the quantum fluctuations around the
Fermi points, which are responsible for the long-distance correlations and entanglement in the system.\\

To account for these fluctuations, we construct a low-energy effective field theory by expanding the lattice fermions around the two edges of the time-dependent Fermi sea~\cite{ADSV-16,DSVC-17,RSC-22}. Introducing a lattice spacing $a$ and the continuum coordinate $x=a(n-1/2)$, we write
\be\label{eq:DiracExpansion}
\frac{\hat c_n}{\sqrt a}\simeq \eE^{\ir\Theta_+(x,t)}\hat\psi_+(x,t)+\eE^{\ir\Theta_-(x,t)}\hat\psi_-(x,t),
\ee
where $\hat\psi_\pm$ denote slowly varying fermionic fields  {associated with the two local Fermi points $p_\pm$}, respectively. For simplicity, we set $a=1$ hereafter. The phases $\Theta_\pm(x,t)$ account for the spatial and temporal dependence of the underlying Fermi points. In particular, their spatial derivatives reproduce the local Fermi momenta
\be
\partial_x\Theta_\pm(x,t)=p_\pm(x,t).
\ee
Out of equilibrium, these phases also acquire a nontrivial time dependence~\cite{DSVC-17,RBD-19, SRCD-23}. This can be determined semiclassically from the local single-particle dispersion relation $\varepsilon=-\cos p+x/\xi(t)$, yielding
\be\label{eq:HJPhases}
\partial_t\Theta_\pm(x,t)+\varepsilon[p_\pm(x,t),x,t]=0.
\ee
Equivalently, one can specify $\Theta_\pm$ through the differential~\cite{DSVC-17,RBD-19, SRCD-23}
\be\label{eq:SemiclassicalPhases}
\dd\Theta_\pm =p_\pm(x,t)\dd x -\varepsilon[p_\pm(x,t),x,t]\dd t.
\ee
The consistency of these two relations requires $\partial_t p_\pm=-\partial_x\varepsilon[p_\pm,x,t]$, which is precisely the hydrodynamic equation \eqref{eq:hydroedge} for the Fermi points derived above. Thus, the semiclassical phases are completely determined by the evolving Fermi surface, up to irrelevant constants due to the integration.

For the driven gradient chain, using the solution \eqref{eq:fermi} for $p_\pm(x,t)$, the phases can be integrated explicitly. One finds,  up to irrelevant integration constants,
\be\label{eq:ExplicitWKBPhases}
\Theta_\pm(x,t)=x\theta(t) \pm\left[ x\arccos\frac{x}{\ell(t)} -\sqrt{\ell^2(t)-x^2} \right].
\ee
Here, the first contribution describes the momentum shift induced by the driving, while the second accounts for the spatial variation of the Fermi sea.\\

To derive the low-energy theory, we substitute the decomposition \eref{eq:DiracExpansion} into the Heisenberg equation generated by the lattice Hamiltonian~\eqref{eq:Ht},
\be
-\ir\de_t\hat c_n=[\hat H(t),\hat c_n]=\frac12(\hat c_{n+1}+\hat c_{n-1})-xF(t)\hat c_n.
\ee
We proceed by expanding the hopping terms to leading order in spatial derivatives and neglecting the rapidly oscillating contributions mixing the two Fermi branches. Using $\Theta_\alpha(x\pm1,t)-\Theta_\alpha(x,t)\simeq\pm p_\alpha+\frac12\de_xp_\alpha$, we obtain
\be\label{eq:DiracDerivation}
\begin{aligned}
\ir\de_t\hat\psi_\alpha&=\left[\varepsilon_\alpha+\de_t\Theta_\alpha-\ir\left(v_\alpha\de_x+\frac12\de_xv_\alpha\right)\right]\hat\psi_\alpha\\
&=-\ir\left(v_\alpha\de_x+\frac12\de_xv_\alpha\right)\hat\psi_\alpha,
\end{aligned}
\ee
where $\varepsilon_\alpha=\varepsilon[p_\alpha(x,t),x,t]$ and $v_\alpha=\sin p_\alpha(x,t)$, consistently with eq.~\eqref{eq:vpm}. In the last line, we used eq.~ \eref{eq:HJPhases} to cancel the local energy contribution. The resulting dynamics is generated by the effective Hamiltonian
\be\label{eq:EffectiveDiracH}
\hat H_\text{low}(t)=-\ir\sum_{\alpha=\pm}\int\dd x\,\hat\psi_\alpha^\dagger \left[v_\alpha\de_x+\frac12\de_xv_\alpha \right]\hat\psi_\alpha.
\ee
The low-energy theory is therefore a massless Dirac fermion with two chiral components propagating along the characteristics $\dd x/\dd t=v_\pm(x,t)$. Its action can be written as
\be\label{eq:DiracAction}
S_{\rm low}=\ir\int\dd t\,\dd x \sum_{\alpha=\pm} \hat\psi_\alpha^\dagger \left(\partial_t+v_\alpha\partial_x+\frac12\partial_x v_\alpha\right)\hat\psi_\alpha.
\ee
In the nonequilibrium and inhomogeneous setting, the two chiral velocities are neither constant nor opposite. Their space-time dependence can be incorporated into an effective curved metric, whose null directions coincide with the chiral
characteristics~\cite{DSVC-17,RSC-22}
\be\label{eq:DiracMetric}
\dd s^2=
(\dd x-v_+\dd t)(\dd x-v_-\dd t).
\ee
\subsection{Isothermal coordinates}

\begin{figure}[t]
    \centering
    \includegraphics[width=\linewidth]{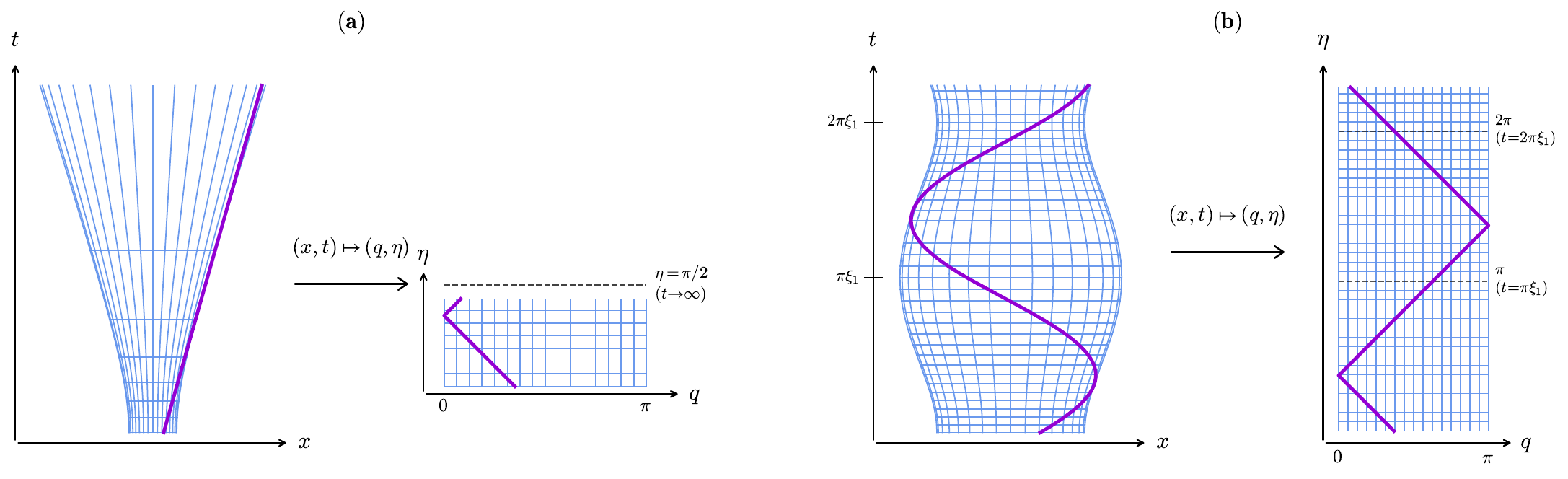}
    \caption{Mapping $(x,t)\mapsto (q,\eta)$ from physical to isothermal coordinates \eqref{eq:isothermal}. The blue grid shows lines of constant $q\in[0,\pi]$ and constant conformal time $\eta(t)$, while the violet curve tracks a chiral null geodesic ($q\pm\eta=\text{const}$) reflecting off the boundaries $q=0,\pi$ of the fluctuating region $|x|<\ell(t)$. Panel~{\bf(a)}~--~ Illustration of the conformal mapping for the switch-off protocol $\xi(t>0)\to\infty$, for which $\ell(t)=\sqrt{\xi_0^2+t^2}$~\cite{EIP-09}.  Panel~{\bf(b)}~--~ Conformal mapping for the sudden quench $\xi_0\to\xi_1$ with $\xi_1/\xi_0=1.25$. In this case, $\ell(t)=\sqrt{\xi_0^2+ 4\xi_1(\xi_1-\xi_0)\sin^2\tfrac{t}{2\xi_1}}$~\cite{EBS-26}, and the correlated region undergoes a periodic modulation.} 
    \label{fig:Isocoord}
\end{figure}

For the driven gradient chain, the change of variables to the isothermal coordinates for the line element in eq.~\eqref{eq:DiracMetric} can be written explicitly. We use $x=\ell(t)\cos q$ and eq.~\eqref{eq:elltheta}, which give
\be\label{eq:qtransport}
(\partial_t+v_\pm\partial_x)q=\mp\frac{\cos\theta(t)}{\ell(t)}.
\ee
Defining
\be\label{eq:isothermal}
 {\eta}(t)=\int_0^t\dd t'\,\frac{\cos\theta(t')}{\ell(t')},\qquad
z_\pm(x,t)=q(x,t)\pm {\eta}(t),
\ee
we have
\be
(\partial_t+v_\pm\partial_x)z_\pm=0.
\ee
The metric is therefore Weyl equivalent to the flat one,
\be\label{eq:Weyl}
\dd s^2=\eE^{2\sigma(x,t)}(\dd q^2-\dd {\eta}^2)=\eE^{2\sigma(x,t)}\dd z_+\dd z_-,\qquad
\eE^{2\sigma(x,t)}=\ell^2(t)\sin^2q=\ell^2(t)-x^2.
\ee
Note that the time dependence induced by the external driving $\xi(t)$ is entirely contained in the scale $\ell(t)$ and the time reparametrization $ {\eta}(t)$. Hence, in the isothermal basis, the low-energy quantum fluctuations can be described by a massless Dirac theory in a standard conformally flat space-time, see also Refs.~\cite{ADSV-16,DSVC-17,RSC-22}. \\

The mapping from the physical coordinates $(x,t)$ to isothermal ones $(q,\eta)$ is illustrated in Fig.~\ref{fig:Isocoord} for two driving protocols. This provides the starting point for the CFT calculation of the EH developed in the following section.

\section{Entanglement Hamiltonian from CFT}\label{sec:cft}
Having established the low-energy description in terms of a massless Dirac fermion in curved spacetime, we now turn to the calculation of the EH using CFT. We consider a semi-infinite subsystem $A=[x_0,\infty)$, with the entangling point $x_0$ lying inside the fluctuating region, $|x_0|<\ell(t)$. In the hydrodynamic limit, the state is fully occupied or empty outside this region. Therefore, only the interval $[x_0,\ell(t)]$ contributes to the entanglement. For a lighter notation, we shall denote the interface width $\ell(t)$ simply by $\ell$ in the equations below.\\

\begin{figure}[t]
\centering
\includegraphics[width=\textwidth]{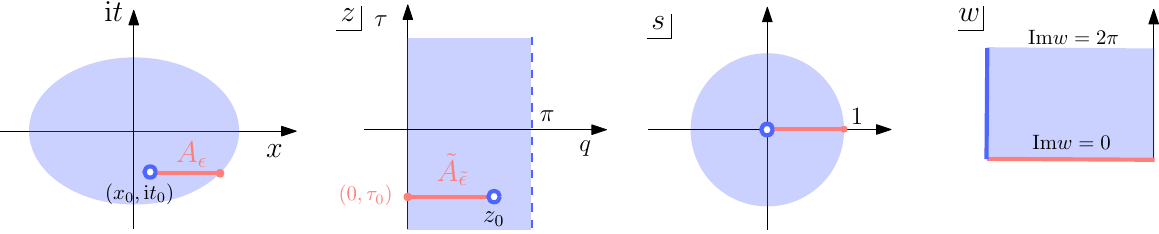}
\caption{Conformal mapping used to compute the EH. The inhomogeneous domain is first mapped to a strip in isothermal coordinates, then to the upper-half plane and the unit disk, and finally to the logarithmic image of the annulus. The red line represents the regularized subsystem.}
\label{fig:CFTmap}
\end{figure}

In the path-integral representation, the reduced density matrix $\hat\rho_A$ is obtained by integrating over the Euclidean spacetime with an open cut along the subsystem. We introduce a short-distance cutoff $\epsilon$ around the entangling point, so that the regularized interval is $A_\epsilon=[x_0+\epsilon,\ell]$. Following the approach of Cardy and Tonni~\cite{CT-16}, adapted to inhomogeneous systems~\cite{TRLS-18,RSC-22}, the EH can be obtained by mapping the resulting cut Euclidean domain to an annulus through a sequence of conformal transformations, see Fig.~\ref{fig:CFTmap} for an illustration.\\

We first introduce the isothermal coordinates derived in the previous section. Upon continuation to the Euclidean time $ {\tau}\equiv \ir  {\eta}$, the corresponding geometry is mapped to the infinite vertical strip
\be
\mc S=\{z=q+\ir {\tau}\mid 0\leq q\leq\pi,\  {\tau}\in\mathbb R\}.
\ee
The two boundaries of the fluctuating region, $x=\pm\ell$, correspond respectively to $q=0$ and $q=\pi$, as illustrated in the second panel of Fig.~\ref{fig:CFTmap}. At a fixed Euclidean time $ {\tau_0}$, the entangling point is mapped to $z_0=q_0+\ir {\tau_0}$, where $q_0=\arccos(x_0/\ell)$. The regularized subsystem is thus represented by the segment $\tilde A_{\tilde\epsilon}=[\ir {\tau_0},q_0-\tilde\epsilon+\ir {\tau_0}]$, with $\tilde\epsilon$ the corresponding cutoff in the isothermal coordinate. Following Ref.~\cite{RSC-22}, we map the strip to the upper-half plane (UHP) through the exponential transformation $u=\eE^{\ir z}$, followed by a dilation $\zeta(u)=\eE^{ {\tau_0}}u$. Under this mapping, the subsystem is sent to an arc of the unit circumference, with endpoints $\zeta_0=\zeta(z_0)$ and $\zeta_1=1$. We then perform a M\"obius transformation mapping the UHP to the unit disk, such that the image of the entangling point lies at its center and the image of $\zeta_1$ lies on the real axis. This is achieved by
\be
s(\zeta)=\left(\frac{1-\bar\zeta_0}{1-\zeta_0}\right)\frac{\zeta-\zeta_0}{\zeta-\bar\zeta_0}.
\ee
Finally, taking the logarithm maps the punctured disk to the logarithmic image of an annulus, giving the composite conformal transformation
\be\label{eq:annulus}
w(z)=\log s(\zeta(z))=\log\left[\left(\frac{1-\bar\zeta_0}{1-\zeta_0}\right)\frac{\zeta-\zeta_0}{\zeta-\bar\zeta_0}\right]=\log\left[\frac{\sin[(z_0-z)/2]}{\sin[(z+\bar z_0)/2]}\right].
\ee
The derivative of this transformation determines the spatial weight entering the entanglement Hamiltonian. Explicitly, we obtain
\be\label{eq:wprimeDW}
w'(z)=\frac{\sin q_0}{\cos q_0-\cos(z-\ir {\tau_0})}.
\ee
In the annulus geometry, the EH is the generator of translations along the angular direction. With the convention $\hat\rho_A\propto\exp(-\hat{\mc H}_A)$, it reads
\be\label{eq:EHannulus}
\hat{\mc H}_A=2\pi\left[\int_{w(A_{\epsilon})}T(w)\dd w+\int_{\bar w(A_{\epsilon})}\bar T(\bar w)\dd\bar w\right].
\ee
Here, the operators $T(w)$ and $\bar T(\bar w)$ denote the holomorphic and antiholomorphic components of the stress tensor of the massless Dirac theory in the isothermal coordinates, see Fig.~\ref{fig:CFTmap}.
To express \eqref{eq:EHannulus} in the strip geometry, we use the conformal transformation law $T(w)\simeq(\dd z/\dd w)^2T(z)$, and similarly for the antiholomorphic component, neglecting contributions proportional to the identity from the Schwarzian derivative. We thus obtain
\be
\hat{\mc H}_A=2\pi\left[\int_{\tilde A_{\tilde\epsilon}}\frac{T(z)}{w'(z)}\dd z+\int_{\bar{\tilde A}_{\tilde\epsilon}}\frac{\bar T(\bar z)}{\bar w'(\bar z)}\dd\bar z\right].
\ee

To relate $T(z)$ and $\bar T(\bar z)$  to the chiral fields introduced above, we define the fermionic fields on the strip as $\hat\chi_\pm(q)=\sqrt{\ell\sin q}\,\hat\psi_\pm(x(q))$, with $x(q)=\ell\cos q$. Within our conventions, one finds
\be\label{eq:ChiralStressTensor}
T(z)=-\frac{\ir}{2}:\hat\chi_-^\dagger\overleftrightarrow{\de_z}\hat\chi_-:,\qquad
\bar T(\bar z)=\frac{\ir}{2}:\hat\chi_+^\dagger\overleftrightarrow{\de_{\bar z}}\hat\chi_+:.
\ee
where $f\overleftrightarrow{\de_z}g=f\de_zg-(\de_zf)g$, and $:(\cdots):$ denotes normal ordering. Notice that, since $q$ decreases with $x$, the holomorphic component is associated with the left-moving field $\hat\psi_-$, while the antiholomorphic component is associated with the right-moving field $\hat\psi_+$.\\

We now parametrize the integration contour along the constant-time slice $z=q+\ir {\tau_0}\equiv z_+$, and $\bar z \equiv z_-$. Since the physical subsystem extends from the entangling point to the right boundary, the corresponding contour runs from $q_0-\tilde\epsilon$ to  {zero}. Reversing the integration limits and using eq.~\eqref{eq:wprimeDW}, we obtain the EH in the strip geometry,
\be\label{eq:HAstrip}
\hat{\mc H}_A=2\pi\int_0^{q_0}\dd q\,\frac{\cos q-\cos q_0}{\sin q_0}\left[T(q+\ir {\tau_0})+\bar T(q-\ir {\tau_0})\right].
\ee

The final step consists in transforming back to the physical spatial coordinate $x=\ell\cos q$. Since the metric in the isothermal coordinates is conformally flat, the chiral components of the energy-momentum tensor transform as
\be\label{eq:Tcoord}
T(z)=\eE^{2\sigma(x)}T_+(x),\qquad
\bar T(\bar z)=\eE^{2\sigma(x)}T_-(x).
\ee

where
\be\label{eq:PhysicalStressTensor}
T_+(x)=-\frac{\ir}{2}:\hat\psi_+^\dagger(x)\overleftrightarrow{\de_x}\hat\psi_+(x):,\qquad T_-(x)=\frac{\ir}{2}:\hat\psi_-^\dagger(x)\overleftrightarrow{\de_x}\hat\psi_-(x):.
\ee
Moreover, the spatial measure transforms as $\dd q=-\eE^{-\sigma(x)}\dd x$. Substituting these relations into eq.~\eqref{eq:HAstrip}, and using $\cos q=x/\ell$ and $\sin q_0=\sqrt{1-x_0^2/\ell^2}$, we find
\be\label{eq:EHinhom}
\hat{\mc H}_A=2\pi\int_{x_0}^{\ell}\dd x\,(x-x_0)\sqrt{\frac{\ell^2-x^2}{\ell^2-x_0^2}}\left[T_+(x)+T_-(x)\right].
\ee
In the particular limit $\ell\to t$ corresponding to the domain-wall melting problem, we recover the EH derived in Ref.~\cite{RSC-22}. Recalling the expression of the relative Fermi velocity in eq.~\eqref{eq:vdvr}, the result can be rewritten as
\be\label{eq:EHCFT-off}
\hat{\mc H}_A(t)=2\pi\int_{x_0}^{\ell}\dd x\,(x-x_0)\frac{v_r(x,t)}{v_r(x_0,t)}T_{00}(x),
\ee
where $T_{00}(x)=T_+(x)+T_-(x)$. Interpreting $v_r(x,t)T_{00}(x)$ as the \emph{comoving} energy density, this expression has the expected Bisognano-Wichmann structure, with a local weight vanishing linearly at the entangling point. Note that the inhomogeneity of the system enters only through the ratio of the velocities, thus Eq.~\eqref{eq:EHinhom} can be equivalently rewritten in terms of the Fermi velocity $v_F^{\rm eq}(x;\ell)=\sqrt{1-x^2/\ell^2}$ associated to the equilibrium problem with interface width $\ell$. Namely,
\be\label{eq:EHCFT}
\hat{\mc H}_A(t)=2\pi\int_{x_0}^{\ell}\dd x\,\tilde{\beta}(x;\ell)v_F^{\rm eq}(x;\ell)T_{00}(x),
\ee
with coefficient of the energy density in the equilibrium reference $v_F^{\rm eq}(x;\ell) T_{00}(x)$ given by 
\begin{equation}
    \label{eq:betatilde}
    \tilde{\beta}(x,t)=\frac{(x-x_0)}{v_F^{\mathrm{eq}}(x_0;\ell)}.
\end{equation}
This is precisely the result found in \cite{BE-24}, expressed in terms of comoving Dirac fields.
\subsection{Comoving vs total energy density}

The EH obtained in eq.~\eqref{eq:EHCFT-off} involves only the  {comoving energy density  {$v_r(x;t)T_{00}$} of the effective Dirac theory}. Since the system is out of equilibrium, one might also expect a contribution from the  { momentum density, proportional to the $T_{01}=T_+-T_-$ component of the stress tensor}. Indeed, such a term enters the Hamiltonian governing the time evolution of the low-energy excitations. Starting from eq.~\eqref{eq:EffectiveDiracH}, we write
\be
\hat H_{\rm low}(t)=\int\dd x\,\mc E_{\rm low}(x,t),
\ee
with energy density
\be
\mc E_{\rm low}(x,t)=v_+(x,t)T_+(x,t)-v_-(x,t)T_-(x,t)
\ee
and $T_+$ and $T_-$ defined in eq.~\eqref{eq:PhysicalStressTensor}. Unlike the EH, this operator depends on the physical propagation velocities of the two chiral modes. 
It follows that
\be\label{eq:LaboratoryEnergy}
\mc E_{\rm low}(x,t)=v_{\rm r}(x,t)T_{00}(x,t)+v_{\rm d}(x,t)T_{01}(x,t).
\ee
The first term describes the relative propagation of the two chiral excitations, while the second accounts for their common drift.

We clarify here why the latter term does not appear in the EH. Recall that the fermionic operators were expanded in eq.~\eqref{eq:DiracExpansion} around the time-dependent Fermi points $p_\pm(x,t)=\theta(t)\pm q(x,t)$. The phases $\Theta_\pm(x,t)$ contain a common contribution $x\theta(t)$, which accounts for the shift of the Fermi sea. The fields $\hat\psi_\pm$ are therefore defined relative to the moving Fermi points, which we refer to as the \emph{comoving representation}. The absence of a momentum contribution in the EH can be understood from eq.~\eqref{eq:EHcovariance}. Indeed, the hopping amplitudes satisfy $\mathsf{H}_{j,j+r}(t)=\eE^{-\ir r\theta(t)}\mathsf{H}_{j,j+r}^{\rm eq}[\ell(t)]$. Expanding the fermionic operators around $p_\pm(x,t)$, the corresponding phases combine as
\be
\eE^{-\ir r\theta(t)}\eE^{\ir r p_\pm(x,t)}=\eE^{\pm\ir r q(x,t)}.
\ee
Thus, the phase shift cancels, and the coefficients of the derivative terms in the continuum EH are opposite for the two chiral branches, exactly as in the equilibrium problem. Their combination gives $T_++T_-=T_{00}$, with no additional contribution proportional to $T_{01}$. This explains why eq.~\eqref{eq:EHCFT} retains the equilibrium form when expressed in terms of the comoving fields.

Hence, the momentum density enters the generator of physical-time evolution of the low-energy fields, but not the EH. This distinction is particularly evident in the domain-wall melting limit, where $\theta(t)\to\pi/2$ and $v_+(x,t)=v_-(x,t)=x/t$. In this case, $\mc E_{\rm low}=(x/t)T_{01}$, whereas the EH remains proportional to $T_{00}$, as in eq.~\eqref{eq:EHinhom}, consistently with Ref.~\cite{RSC-22}. The two operators therefore have different structures out of equilibrium, even though they are expressed in terms of the same Dirac fields. Thus, for the out-of-equilibrium case, the EH is not a local deformation of the instantenous physical Hamiltonian. In the next section, we will show that the EH can instead be expressed as a deformation of a dynamical invariant.

\section{Dynamical invariant and commuting operator}\label{sec:commuting}
A remarkable feature of the equilibrium gradient chain is that, for a semi-infinite subsystem, the reduced correlation matrix commutes with a tridiagonal matrix ~\cite{BOO-00},  {which has the form of a linear deformation of the hopping Hamiltonian}~\cite{BE-24}. We now show how this construction extends to a general driving protocol. The key ingredient is to build a \emph{dynamical invariant} associated to the time-dependent Hamiltonian \eqref{eq:Ht}.

\subsection{Dynamical invariant}

Following Lewis and Riesenfeld~\cite{LR-69}, a dynamical invariant is a time-dependent Hermitian operator $\hat I(t)$ satisfying
\be\label{eq:DynInv}
\de_t\hat I(t)+\ir[\hat H(t),\hat I(t)]=0.
\ee
This condition ensures that its expectation value is conserved under the time evolution generated by $\hat H(t)$. We seek an invariant satisfying $\hat I(0)=\hat H(0)$, whose time dependence can be determined directly from the exact solution of the gradient chain. The Hamiltonian \eqref{eq:Ht} consists of a linear potential and uniform nearest-neighbour hopping. Introducing $\hat X=\sum_n(n-1/2)\hat c_n^\dagger\hat c_n$ and $\hat K=\sum_n\hat c_n^\dagger\hat c_{n+1}$, one has
\be
[\hat X,\hat K]=-\hat K,\qquad [\hat X,\hat K^\dagger]=\hat K^\dagger,\qquad [\hat K,\hat K^\dagger]=0.
\ee
Hence, on the infinite lattice, these operators form a closed algebra under commutation, see also Ref.~\cite{GP-17}. It follows that the time evolution cannot generate longer-range hopping terms, and we can look for an invariant of the same quadratic form as the initial Hamiltonian, with a time-dependent complex hopping amplitude $ {\gamma}(t)$:
\be\label{eq:invariant}
\hat I(t)=\sum_{n\in\mathbb{Z}}\frac{n-1/2}{\xi_0}\hat c_n^\dagger\hat c_n-\frac{1}{2\xi_0}\sum_{n\in\mathbb{Z}}\left[ {\gamma}(t)\hat c_n^\dagger\hat c_{n+1}+ {\gamma}^*(t)\hat c_{n+1}^\dagger\hat c_n\right].
\ee
Requiring that $\hat I(0)=\hat H(0)$ fixes $ {\gamma}(0)=\xi_0$. Substituting this ansatz into eq.~\eqref{eq:DynInv} and using the commutation relations above, we obtain
\be
\de_t\hat I(t)+\ir[\hat H(t),\hat I(t)]=-\frac{1}{2\xi_0}\sum_{n\in\mathbb{Z}}\left[\left(\dot{  {\gamma}}-\frac{\ir  {\gamma}}{\xi(t)}+\ir\right)\hat c_n^\dagger\hat c_{n+1}+\mathrm{h.c.}\right]=0,
\ee
which reduces to the ordinary differential equation
\be\label{eq:invariantODE}
\ir\dot{ {\gamma}}(t)=1-\frac{ {\gamma}(t)}{\xi(t)},\qquad  {\gamma}(0)=\xi_0.
\ee
Remarkably, this equation is already solved by the functions $\ell(t)$ and $\theta(t)$ introduced in Sec.~\ref{sec:model}. Indeed, using eq.~\eqref{eq:elltheta} one can verify that
\be
 {\gamma}(t)=\ell(t)\eE^{-\ir\theta(t)}
\ee
is a solution. The non-vanishing matrix elements of the dynamical invariant, written as $\hat I(t)=\sum_{n,m}\hat c_n^\dagger \mathsf I_{nm}(t)\hat c_m$, are therefore
\be\label{eq:invariantComponents}
\mathsf I_{nn}(t)=\frac{n-1/2}{\xi_0},\qquad \mathsf I_{n,n+1}(t)=\left(\mathsf I_{n+1,n}(t)\right)^*=-\frac{\ell(t)}{2\xi_0}\eE^{-\ir\theta(t)}.
\ee
The dynamical invariant is therefore tridiagonal at all times, with the time dependence entirely encoded in the interface width $\ell(t)$ and phase $\theta(t)$.

 {For the switch-off protocol $\xi(t>0)\to\infty$, one has $\ell(t)=\sqrt{\xi_0^2+t^2}$ and
$\theta(t)=\arctan(t/\xi_0)$~\cite{EIP-09}. Therefore,
$\ell(t)\eE^{-\ir\theta(t)}=\xi_0-\ir t$, and the
dynamical invariant reduces to
\be
\hat I(t)=\hat H(0)+\frac{\ir t}{2\xi_0}
(\hat K-\hat K^\dagger).
\ee
Up to an overall normalization, this operator coincides with the emergent local parent Hamiltonian obtained in Ref.~\cite{VIR-17}. Here, instead, we identify it as a dynamical invariant and extend the construction to arbitrary driving protocols.\\

 We now proceed to show that, in the continuum limit, the EH in \eqref{eq:EHCFT} is the deformation of the dynamical invariant. From the matrix elements \eqref{eq:invariantComponents}, the local single-particle dispersion of the dynamical invariant is 
\begin{equation}
  \varepsilon_{I}(p,x,t)=\frac{1}{\xi_0}\left[ x- \ell(t)\cos(p-\theta(t)) \right].
\end{equation}
Evaluating this dispersion and its derivative at the Fermi points $p_\pm(x,t)=\theta(t)\pm q(x,t)$, we obtain
\be\label{eq:Tdispersion}
\varepsilon_{ I}(p_\pm,x,t)=0,\qquad \left.\de_p\varepsilon_{ I}(p,x,t)\right|_{p=p_\pm}=\pm \frac{\ell(t)}{\xi_0}v_F^{\mathrm{eq}}[x;\ell(t)].
\ee
 The first identity shows that the contributions proportional to the local fermionic densities cancel exactly at leading order, while the second determines the coefficients of the derivative terms. Expanding around the two Fermi points, as in the derivation of the low-energy Hamiltonian \eqref{eq:EffectiveDiracH}, we find
\be
\hat{I}(t)\simeq-\frac{\ir}{2}\sum_{\alpha=\pm}\int_{-\ell(t)}^{\ell(t)}\dd x\,\left.\de_p\varepsilon_{ I}\right|_{p=p_\alpha}:\hat\psi_\alpha^\dagger\overleftrightarrow{\de_x}\hat\psi_\alpha:.
\ee
Recalling that $T_{00}(x)=T_+(x)+T_-(x)$, with the chiral components defined in eq.~\eqref{eq:PhysicalStressTensor}, we arrive at
\be\label{eq:Icontinuum}
\hat{ I}(t)\simeq \frac{\ell(t)}{\xi_0}\int_{-\ell(t)}^{\ell(t)}\dd x\,v_F^{\mathrm{eq}}[x;\ell(t)]T_{00}(x).
\ee
Comparing with eq.~\eqref{eq:EHCFT}, we see that the continuum EH takes the form of a linear spatial deformation of the dynamical invariant~\eqref{eq:Icontinuum}, up to a time-dependent scale factor.

\subsection{Commuting operator}
We now show that the linear deformation of the dynamical invariant constructed above commutes exactly with the lattice EH. Our starting point is the equilibrium construction of Ref.~\cite{BE-24}, where a tridiagonal matrix was shown to commute with the correlation matrix of the gradient chain restricted to a semi-infinite subsystem.\\

Let us consider $A=\{s+1,s+2,\ldots\}\subset \mathbb{Z}$, with the entangling cut at $x_0=s$. At equilibrium, the commuting operator $\hat{\mc T}_A^{\rm eq}=\sum_{n,m\in A}\hat c_n^\dagger \, \mathsf T_{nm}^{\rm eq} \, \hat c_m$ has non-vanishing matrix elements~\cite{BE-24}
\be\label{eq:Tstatic}
\mathsf T_{n,n+1}^{\rm eq}=\mathsf T_{n+1,n}^{\rm eq}=n-s,\qquad \mathsf T_{n,n}^{\rm eq}=-\frac{2}{\ell}\left(n-\frac12\right)\left(n-\frac12-s\right).
\ee
These expressions have the structure of a lattice Bisognano-Wichmann deformation of the gradient Hamiltonian: the hopping and potential terms are multiplied by their respective distances from the entangling cut. The spatial weight is evaluated at the bond midpoint $x=n$ for the hopping term and at the site position $x=n-1/2$ for the diagonal term.\\

Using the transformation \eqref{eq:EHcovariance}, it is straightforward to 
construct the commuting tridiagonal matrix for the driven chain as
\be\label{eq:Tdriven}
\mathsf T_A(t)=D_A(t)\; \mathsf T_A^{\rm eq}[\ell(t)]\; D_A^\dagger(t).
\ee
Indeed, it immediately follows that
\be\label{eq:commutation}
[ {\mathsf{H}}_A(t),\mathsf T_A(t)]=D_A(t)\; [ {\mathsf{H}}_A^{\rm eq}(\ell(t)),\mathsf T_A^{\rm eq}(\ell(t))]\; D_A^\dagger(t)=0.
\ee
The matrix elements then read
\be\label{eq:TdrivenComponents}
\mathsf T_{n,n+1}(t)=T^*_{n+1,n}(t)=(n-s)\eE^{-\ir\theta(t)},\qquad \mathsf T_{n,n}(t)=-\frac{2}{\ell(t)}\left(n-\frac12\right)\left(n-\frac12-s\right),
\ee
and correspond precisely to a linear deformation of those \eqref{eq:invariantComponents} of the dynamical invariant
\be\label{eq:TfromInvariant}
\mathsf T_{n,n+1}(t)=-\frac{2\xi_0}{\ell(t)}(n-s)\mathsf I_{n,n+1}(t),\qquad \mathsf T_{n,n}(t)=-\frac{2\xi_0}{\ell(t)}\left(n-\frac12-s\right)\mathsf I_{nn}(t).
\ee

Although the commuting operator and the entanglement Hamiltonian share the same single-particle eigenfunctions, their spectra are generally different. Their relation becomes particularly simple in the continuum limit, where the form of $\hat{\mc T}_A(t)$ can immediately be obtained from that of the dynamical invariant in \eqref{eq:Icontinuum}. Applying the same expansion around the local Fermi points as in the previous subsection together with \eqref{eq:TfromInvariant}, we obtain
\be\label{eq:Tcontinuum}
\hat{\mc T}_A(t)\simeq-2\int_{x_0}^{\ell(t)}\dd x\,(x-x_0)\,v_F^{\mathrm{eq}}[x;\ell(t)]\,T_{00}(x).
\ee
Comparing this expression with the CFT prediction \eqref{eq:EHCFT}, we find that
\be\label{eq:BWapprox}
\hat{\mc H}^{\rm CFT}_A(t)\simeq -\frac{\pi}{ {v_F^{\mathrm{eq}}[x_0;\ell(t)]}}\hat{\mc T}_A(t).
\ee
This generalizes the equilibrium relation derived in Ref.~\cite{BE-24} to arbitrary driving protocols.\\

Eq.~\eqref{eq:BWapprox} reproduces the local CFT EH in the scaling limit. At finite lattice spacing, however, the exact entanglement Hamiltonian generally contains longer-range hoppings, and its spectrum differs from that of the rescaled commuting operator. We investigate this correspondence numerically in the following section.

\section{Lattice entanglement Hamiltonian and numerical comparison}\label{sec:numerics}
In the previous section, we constructed a tridiagonal operator that commutes exactly with the EH and whose continuum limit reproduces the Bisognano-Wichmann prediction. However, this does not imply that the lattice EH itself has a nearest-neighbor structure. In general, the exact EH contains hopping terms at arbitrary distances, and its local continuum form emerges only after accounting for all these contributions~\cite{ETP-19}.  We thus investigate this correspondence for the driven problem, following the approach of Refs.~\cite{BE-24,RSC-22}. \\

For a Gaussian fermionic state, the EH can be written as
\be\label{eq:EHhoppings}
\hat{\mc H}_A(t)=\sum_{j\in A}\mathsf{H}_{jj}(t)\hat c_j^\dagger\hat c_j+\sum_{r\geq1}\sum_{j,j+r\in A}\left[\mathsf{H}_{j,j+r}(t)\hat c_j^\dagger\hat c_{j+r}+\mathrm{h.c.}\right].
\ee
The hopping amplitudes are generally complex out of equilibrium. However, the exact relation \eqref{eq:EHcovariance} gives
\be
\mathsf{H}_{j,j+r}(t)=\eE^{-\ir r\theta(t)}\mathsf{H}_{j,j+r}^{\rm eq}[\ell(t)],
\ee
where $\mathsf{H}_{j,j+r}^{\rm eq}(\ell)$ are the real hopping amplitudes of the equilibrium gradient chain with interface width $\ell$. Thus, the time dependence of the lattice EH is entirely determined by the evolution of $\ell(t)$ and $\theta(t)$. In particular, the momentum shift induced by the driving can be removed exactly, allowing us to study the continuum limit in the equilibrium reference frame.\\

To derive the continuum limit of the lattice EH, we treat the hopping amplitudes as slowly varying functions of the position $x$ halfway between the two sites connected by the hopping. For a term connecting sites $j$ and $j+r$, this gives $x=j+(r-1)/2$, and we write $\mathsf{H}_r^{\rm eq}(x;\ell)=\mathsf{H}_{j,j+r}^{\rm eq}(\ell)$. We then expand the lattice fermions around the local Fermi points using the Dirac decomposition \eref{eq:DiracExpansion}, with all fields evaluated at the bond midpoint $x$.\\

In the scaling limit, the semiclassical phases vary slowly over a finite number of lattice sites, such that $\Theta_\pm(x+r/2,t)-\Theta_\pm(x-r/2,t)\simeq r p_\pm(x,t)$. Expanding the chiral fields to first order in spatial derivatives and neglecting the rapidly oscillating terms mixing the two Fermi branches, we obtain
\be\label{eq:EHcontinuumExpansion}
\hat c_j^\dagger\hat c_{j+r}\simeq\sum_{\alpha=\pm}\eE^{\ir r p_\alpha(x,t)}\left[\hat\psi_\alpha^\dagger\hat\psi_\alpha+\frac{r}{2}\hat\psi_\alpha^\dagger\overleftrightarrow{\de_x}\hat\psi_\alpha\right].
\ee
Since the hopping amplitudes satisfy $\mathsf{H}_{j,j+r}(t)=\eE^{-\ir r\theta(t)}\mathsf{H}_r^{\rm eq}[x;\ell(t)]$, their phase combines with the semiclassical oscillations as $\eE^{-\ir r\theta(t)}\eE^{\ir r p_\pm(x,t)}=\eE^{\pm\ir rq(x,t)}$. Adding the Hermitian conjugate, we thus find
\be\label{eq:EHcontinuumHopping}
\mathsf{H}_{j,j+r}(t)\hat c_j^\dagger\hat c_{j+r}+\mathrm{h.c.}\simeq 2\mathsf{H}_r^{\rm eq}(x;\ell)\cos(rq)\sum_{\alpha=\pm}:\hat\psi_\alpha^\dagger\hat\psi_\alpha: -2r \mathsf{H}_r^{\rm eq}(x;\ell)\sin(rq)\,T_{00}(x),
\ee
where $\ell=\ell(t)$, $q=q(x,t)$, and we have used the definition of the Dirac energy density $T_{00}(x)=T_+(x)+T_-(x)$ given in eq.~\eqref{eq:PhysicalStressTensor}. Summing over the hopping distances and including the diagonal contribution, we arrive at the continuum expansion
\be\label{eq:EHcontinuum}
\hat{\mc H}_A(t)\simeq\int_A\dd x\,\left(\mu(x,t)\sum_{\alpha=\pm}:\hat\psi_\alpha^\dagger\hat\psi_\alpha: + {2\pi}\beta(x,t)T_{00}(x)\right),
\ee
where
\be
\mu(x,t)=\mathsf{H}_0^{\rm eq}[x;\ell(t)]+2\sum_{r\geq1}\mathsf{H}_r^{\rm eq}[x;\ell(t)]\cos[rq(x,t)]
\ee
and the coefficient of the energy density is
\be\label{eq:profile}
 \beta(x,t)=- {\frac{1}{\pi}}\sum_{r\geq1}r\,\mathsf{H}_r^{\rm eq}[x;\ell(t)]\sin[rq(x,t)].
\ee
The term $\mu(x,t)$ is proportional to the local fermionic density and must vanish at leading order for the continuum EH to recover the CFT prediction.  {Rewriting  $\beta(x,t)=\tilde{\beta}(x,t)v_F^{\mathrm{eq}}[x;\ell(t)]$, the other contribution has precisely the structure of \eqref{eq:EHCFT}}. Notice that  {this second term} receives contributions from hopping terms over all distances. Hence, the full lattice sum must be considered to recover the continuum result, rather than retaining only the nearest-neighbor hopping. The CFT calculation of Sec.~\ref{sec:cft} predicts
\be\label{eq:CFTprofile}
 {\tilde{\beta}^{\rm CFT}(x,t)=\frac{(x-x_0)}{v_F^{\mathrm{eq}}[x_0;\ell(t)]}}.
\ee
For the symmetric bipartition $x_0=0$, where $v_F^{\mathrm{eq}}[0;\ell(t)]=1$, the prediction simplifies to
\be\label{eq:scalingprediction}
 {\frac{\tilde{\beta}^{\rm CFT}(x,t)}{\ell(t)}=\frac{x}{\ell(t)}}.
\ee
Therefore, in the scaling limit, the normalized continuum profile is expected to converge to a universal linear function of the rescaled position $x/\ell(t)$, independently of the driving protocol. This provides a direct prediction to be tested against the exact lattice EH.

\subsection{Numerical tests}
We now test the CFT prediction against the exact lattice EH. Thanks to eq.~\eqref{eq:EHcovariance}, the calculation can be performed entirely in the equilibrium reference frame, using the correlation matrix $C_A^{\rm eq}[\ell(t)]$ constructed from the Bessel orbitals in eq.~\eqref{eq:Ceq}. The corresponding single-particle EH is obtained from eq.~\eqref{eq:EHmatrix}, without explicitly evolving the correlation matrix in time.

To extract the local energy-density coefficient, we sum the contributions from all hopping distances according to eq.~\eqref{eq:profile}. For numerical purposes, it is convenient to perform the sum row-wise and use a symmetrized expression centered at the lattice site $x_i=i-1/2$,
\be\label{eq:numericprofile}
 {\tilde{\beta}(x_i,t)\simeq-\frac{1}{2 \pi v_F^{\mathrm{eq}}[x_i,\ell(t)]}\sum_{j\in A}(j-i)\sin[(j-i)q(x_i,t)]\,\mathsf{H}_{ij}^{\rm eq}[\ell(t)]}.
\ee
Since the equilibrium hopping amplitudes are real and symmetric, the contributions from sites $j=i\pm r$ reproduce eq.~\eqref{eq:profile} when the hopping profiles vary slowly on the scale of $r$. The expression above is therefore expected to become equivalent to the continuum result in the scaling limit, away from the subsystem boundaries. Importantly, the sum must retain the signs of the individual hopping contributions, including those at large distances.\\

The numerical evaluation requires particular care, since the eigenvalues of the reduced correlation matrix accumulate exponentially close to zero and one~\cite{Pes-03}. Consequently, the matrix logarithm entering the EH is highly sensitive to numerical precision. We address this issue using an adaptive high-precision algorithm, which starts from a base precision of 100 digits and that increases the precision until all eigenvalues of $C_A$ are resolved strictly between zero and one. We also check the stability of the results with respect to the  {cutoff} $L$ of the truncated subsystem  {$A_L=[x_0,L)$}. Note that $L$ can be kept relatively small, provided that the fluctuating region is sufficiently far from the artificial boundary, as illustrated in Fig.~\ref{fig:Lconvergence}. In our numerical implementation, the cutoff $L$ is adjusted to the instantaneous interface width, $L=L[\ell(t)]$, and its convergence is checked by increasing $L$ at fixed $\ell$. The scaling limit is indeed controlled by $\ell\gg1$, rather than by the total subsystem size.\\
\begin{figure}[t]
    \centering
    \includegraphics[width=\textwidth]{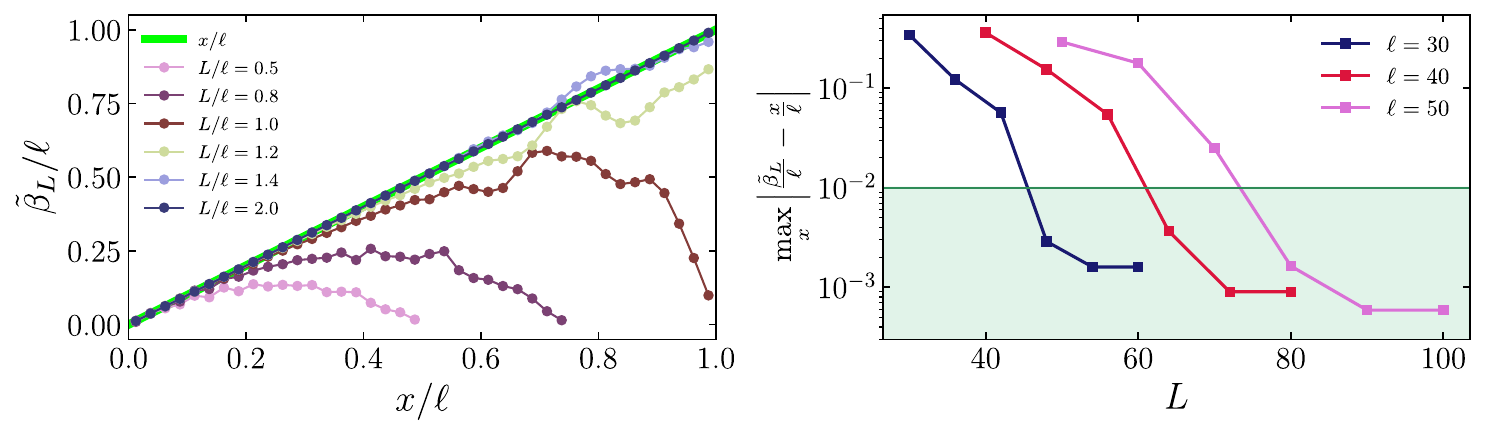}
    \caption{Convergence of the lattice EH profile with $L$ for the subsystem $A_L=[x_0,L)$. \emph{Left panel}~-~Rescaled profiles $\tilde{\beta}_L/\ell$ for different ratios $L/\ell$, at fixed interface width $\ell=40$. The green solid line indicates the CFT prediction $x/\ell$. \emph{Right panel}~--~ Maximum absolute deviation from the CFT prediction, evaluated in the bulk region $0.1<x/\ell<0.85$, as a function of $L$ for three interface widths $\ell$. For fixed $\ell$, the deviation saturates to a plateau as $L$ increases, whose value decreases with increasing $\ell$, consistently with finite-scale corrections to the CFT prediction. The shaded region indicates deviations below $10^{-2}$, which we adopt as our numerical convergence criterion.}
\label{fig:Lconvergence}
\end{figure}

Since the numerical analysis in the equilibrium reference depends on the driving protocol only through $\ell(t)$, we restrict ourselves to a representative periodic modulation of the linear potential. The corresponding evolution of the interface width $\ell(t)$ and phase $\theta(t)$ is shown in Fig.~\ref{fig:protocol}. In Fig.~\ref{fig:numericalchecks}{\bf(a)}, we show the partial sums of eq.~\eqref{eq:numericprofile} as a function of the maximal hopping distance $r_{\max}$, for three positions within the interface. The sums approach the corresponding CFT predictions, showing the importance of including longer-range hopping contributions. We have also verified that the density contribution $\mu$ is strongly suppressed, with $\max_x|\mu/\beta|=O(10^{-4})$ in the bulk region considered. In Fig.~\ref{fig:numericalchecks}{\bf(b)}, we compare the single-particle spectra of the lattice EH and the rescaled commuting operator, finding good agreement near zero entanglement energy, consistently with the continuum prediction. Finally, Fig.~\ref{fig:BWcollapse} shows the rescaled profile $ {\tilde{\beta}(x,t)/\ell(t)}$ at different times. The numerical data collapse onto the CFT prediction $x/\ell(t)$. Although this time dependence follows from the exact mapping to the equilibrium reference frame, the comparison illustrates how the local Bisognano-Wiechmann profile is recovered from the lattice EH throughout the evolution.

\begin{figure}[t]
\centering
\includegraphics[width=\textwidth]{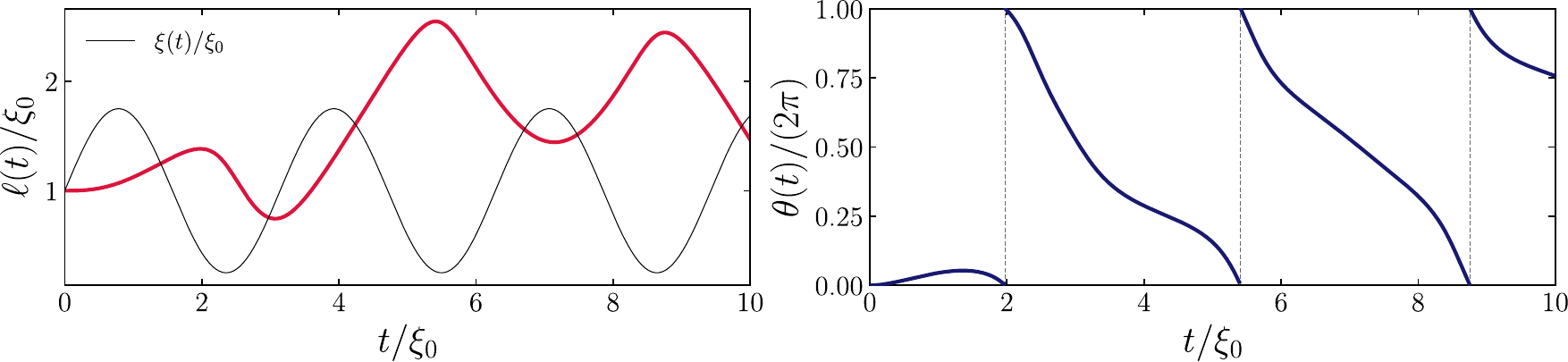}
\caption{Time evolution of the interface width $\ell(t)$ (left panel) and the phase $\theta(t)$ (right panel) for the periodic driving $\xi(t)=\xi_0(1+ 0.75\sin(2t/\xi_0))$. Time and lengths are rescaled by the initial width $\xi_0=40$.
\label{fig:protocol}}
\end{figure}
\begin{figure}[t]
\centering
\includegraphics[width=\textwidth]{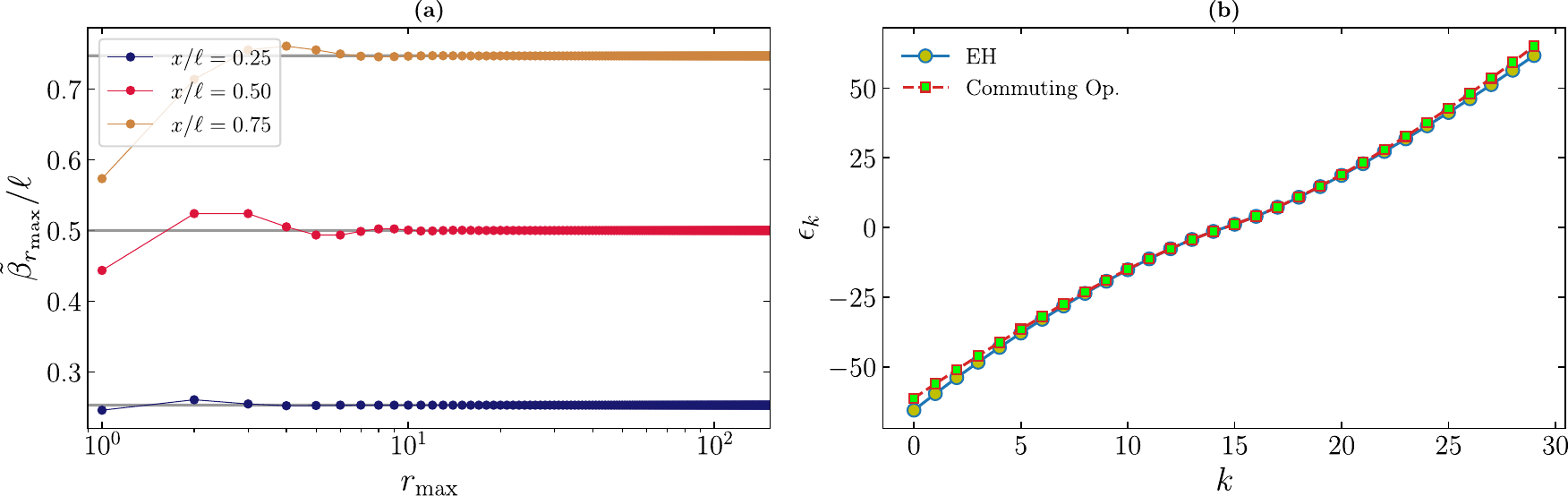}
\caption{Numerical comparison between the lattice EH and the continuum prediction for the driving in Fig.~\ref{fig:protocol}. {\bf(a)}~Partial sums $ {\tilde{\beta}_{r_{\max}}/\ell }$ as a function of the maximal hopping distance $r_{\max}$, for three positions $x/\ell(t_*)$ within the interface, with $t_*/\xi_0=6$ fixed. The horizontal lines indicate the corresponding CFT predictions $x/\ell$. {\bf(b)}~Comparison between the single-particle eigenvalues $\epsilon_k$ of the lattice EH and the rescaled eigenvalues $\widetilde\epsilon_k=-\pi\lambda_k/v_F[x_0,\ell(t_*)]$, where $\lambda_k$ are the eigenvalues of the commuting operator $T_A^{\rm eq}[\ell(t_*)]$. In both panels, we set $x_0=0$.}
\label{fig:numericalchecks}
\end{figure}
\begin{figure}[t]
\centering
\includegraphics[width=.8\textwidth]{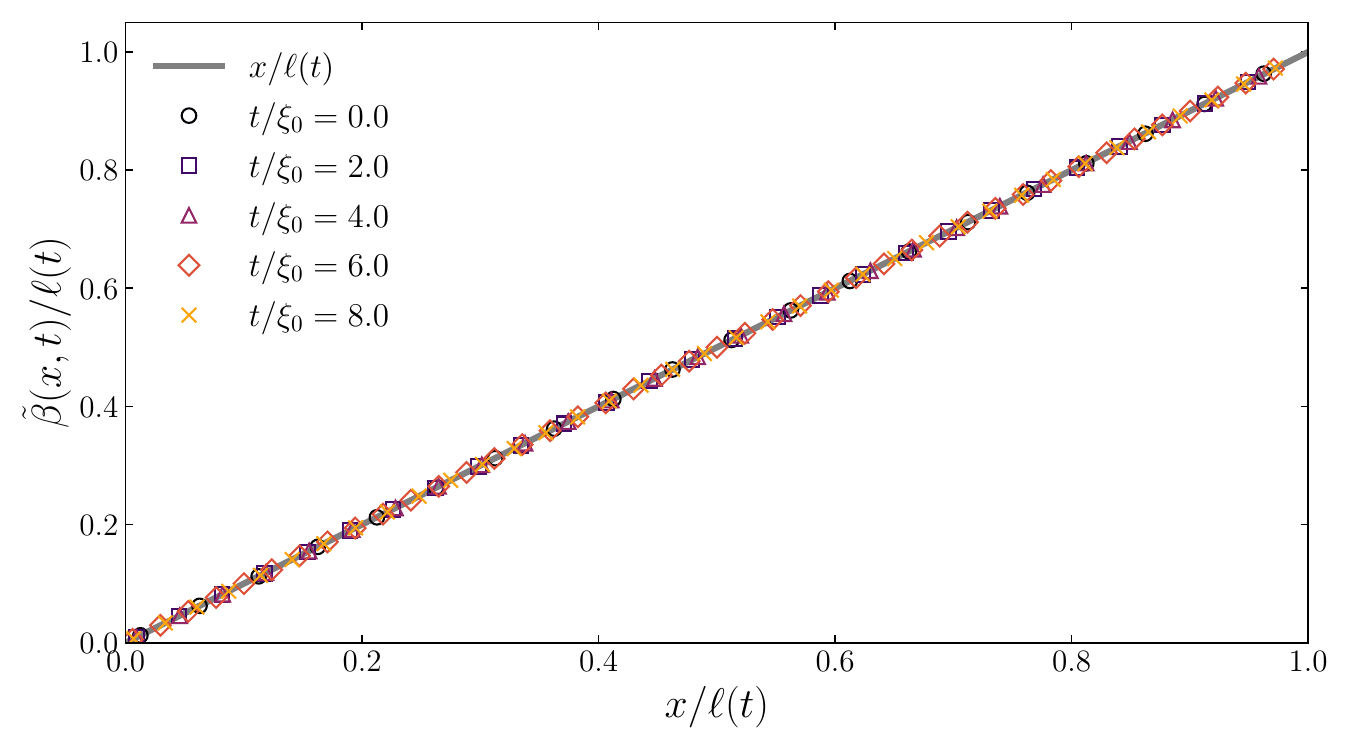}
\caption{Data collapse of the rescaled EH profile $ {\tilde{\beta}(x,t)/\ell(t)}$ in eq.~\eqref{eq:scalingprediction} as a function of $x/\ell(t)$, for the protocol in Fig.~\ref{fig:protocol} at different rescaled times $t/\xi_0$,  and setting $\xi_0=40$. The symbols are numerical results obtained from the exact lattice EH in the equilibrium reference frame, with interface width $\ell(t)$, and for the symmetric bipartition $x_0=0$. The solid grey line represents the CFT prediction $x/\ell(t)$.}
\label{fig:BWcollapse}
\end{figure}
\section{Time-dependent harmonic trap}\label{sec:trap}
As discussed above, the construction developed for the gradient chain can be extended to other quadratic fermionic models and, through fermionization, to one-dimensional hard-core bosons. An important example is the Tonks--Girardeau gas in a time-dependent harmonic trap~\cite{MinguzziGangardt2005,MV-22}. For the semi-infinite bipartition considered below, the Bose-Fermi mapping~\cite{Girardeau-60,CMV-11,MV-22} preserves the entanglement spectrum, and we can work directly with the corresponding free-fermion problem. Its single-particle Hamiltonian is
\be\label{eq:Htrap}
 {\hat H^{\rm TG}(t)=-\frac12\hat\de_x^2+\frac12\omega^2(t)\hat x^2},
\ee
where $\hbar=m=1$ and $\omega(0)=\omega_0$. The initial state is obtained by occupying the lowest $N$ levels, with energies $\omega_k=\omega_0(k+1/2)$.

\subsection{Self-similar evolution and isothermal coordinates}

The time-dependent Schr\"odinger equation admits an exact scaling solution~\cite{MinguzziGangardt2005,Lewis-67,Lewis-68,LR-69}. Denoting by $b(t)$ the scaling factor satisfying the Ermakov-Pinney equation~\cite{Ermakov1880,Pinney-50}
\be\label{eq:Ermakov}
\ddot b(t)+\omega^2(t)b(t)=\frac{\omega_0^2}{b^3(t)},\qquad b(0)=1,\quad\dot b(0)=0,
\ee
one finds that the occupied orbitals evolve according to
\be\label{eq:traporbitals}
\Phi_k(x,t)=\frac{1}{\sqrt{b(t)}}\exp\left[\frac{\ir\dot b(t)}{2b(t)}x^2-\ir\omega_k\int_0^t\frac{\dd s}{b^2(s)}\right]\Phi_k\left(\frac{x}{b(t)},0\right).
\ee
Here $\Phi_k(x,0)$ are the standard single-particle wavefunctions of the harmonic oscillator,
\be\label{eq:trapinitial}
\Phi_k(x,0)=\sqrt{\frac{\sqrt{\omega_0}}{2^k\sqrt{\pi} k!}}\eE^{-\omega_0 x^2/2}\, \text{H}_k(\sqrt{\omega_0}x),
\ee
with $\text{H}_k$ the $k$th Hermite polynomial  {with physical normalization}. Thus the cloud is dilated by $b(t)$ and acquires a position-dependent phase. For a generic driving protocol, eq.~\eqref{eq:Ermakov} is solved numerically and serves as an input to the scaling solution \eqref{eq:traporbitals}. Some cases admit an analytical treatment. For example, after removing the trap at $t=0$, one finds that $b(t)=\sqrt{1+\omega_0^2t^2}$~\cite{MinguzziGangardt2005,Vicari-12}. Note that the scaling factor $b(t)$ is dimensionless. For a gas of $N$ particles, one can introduce the typical length $\ell(t)$ of the cloud as
\be\label{eq:traplength}
\ell(t)=\sqrt{\frac{2N}{\omega_0}}\,b(t),
\ee
where $\sqrt{2N/\omega_0}$ is the initial cloud radius. In terms of this variable, the occupied region for large $N$ corresponds to $|x|\lesssim\ell(t)$~\cite{Vicari-12,SK-17,SUK-18}. \\

The scaling solution also determines the evolution of the Fermi points. In the equilibrium reference system, its boundaries are given by $p_\pm(x,0)=\pm 2N/\ell(0)\sqrt{1-x^2/\ell^2(0)}$. During the dynamics, the Fermi points become~\cite{RBD-19}
\be\label{eq:trapFermiPoints}
p_\pm(x,t)=\frac{\dot\ell(t)}{\ell(t)}x\pm\frac{2N}{\ell(t)}\sqrt{1-\frac{x^2}{\ell^2(t)}}.
\ee
The first term describes the velocity field associated with the expansion or contraction of the gas, while the second gives the local Fermi velocity relative to this motion. Since the single-particle dispersion is quadratic, the two chiral velocities are simply $v_\pm(x,t)=p_\pm(x,t)$.

   As in eq.~\eqref{eq:DiracExpansion}, the low-energy fermionic fields are obtained by expanding around the evolving Fermi points, with semiclassical phases satisfying $ \partial_x\Theta_\pm (x,t)=p_\pm(x,t)$. These fields describe the quantum fluctuations propagating on top of the expanding or contracting cloud. Moreover, as for the gradient chain, the effective low-energy theory can be expressed in isothermal coordinates. We introduce the angular coordinate~\cite{RBD-19,EliezerGray1976}
\be\label{eq:trapq}
q(x,t)=\arccos\frac{x}{\ell(t)},\qquad 0<q<\pi,
\ee
which maps the time-dependent occupied region onto a fixed interval. Using eq.~\eqref{eq:trapFermiPoints}, one finds
\be\label{eq:trapqtransport}
(\de_t+v_\pm\de_x)q(x,t)=\mp\frac{2N}{\ell^2(t)}.
\ee
We can therefore introduce the conformal time
\be\label{eq:trapIso}
 {\eta}(t)=2N\int_0^t\frac{\dd t'}{\ell^2(t')}=\omega_0\int_0^t\frac{\dd t'}{b^2(t')}, 
\ee
and 
\be
z_\pm(x,t)=q(x,t)\pm {\eta}(t),
\ee
such that
\be
(\de_t+v_\pm\de_x)z_\pm=0.
\ee
In these coordinates, the effective metric becomes
\be\label{eq:trapMetric}
\dd s^2=(\dd x-v_+\dd t)(\dd x-v_-\dd t)=\ell^2(t)\sin^2q\,(\dd q^2-\dd {\eta}^2),
\ee
i.e., with Weyl factor $e^{2\sigma(x,t)}=\ell^2(t)-x^2$~\cite{RBD-19}. The fluctuating region is therefore mapped onto the fixed strip $0<q<\pi$, as in the gradient chain. The two models share the same conformally flat geometry, although the evolution of the characteristic length and the conformal time is governed by different equations.

\subsection{Ermakov-Lewis dynamical invariant}

The same scaling transformation allows us to construct the dynamical invariant of the time-dependent harmonic oscillator, following the Ermakov--Lewis approach~\cite{LL-82,LR-69}. Indeed, we consider the unitary transformation
\be\label{eq:trapUnitary}
(\hat U_tf)(x)=\frac{1}{\sqrt{b(t)}} \ \exp\left[\frac{\ir\dot b(t)}{2b(t)} x^2\right]\ f\left(\frac{x}{b(t)}\right),
\ee
such that its action on the position and momentum is
\be\label{eq:trapCanonical}
\hat{U}_t\,\hat x\,\hat{U}_t^\dagger=\frac{\hat{x}}{b(t)},\qquad \hat{U}_t\,(-\ir\hat{\de}_x)\,\hat{U}_t^\dagger=-\ir b(t)\hat{\de}_x-\dot b(t)\hat{x}.
\ee
Applying this transformation to the initial Hamiltonian, we obtain
\be\label{eq:ELinvariant}
\hat{\mathsf I}^{\rm TG}(t)=\hat{U}_t\,   {\hat{H}^{\rm TG}}(0)\,\hat{U}_t^\dagger=\frac12\left[-(b(t)\hat{\de}_x-\ir\dot b(t)\hat{x})^2+\frac{\omega_0^2\hat{x}^2}{b^2(t)}\right].
\ee
Using eq.~\eqref{eq:Ermakov}, one can verify that
\be\label{eq:ELcondition}
\de_t\hat{\mathsf I}^{\rm TG}(t)+\ir[ {\hat{H}^{\rm TG}}(t),\hat{\mathsf I}^{\rm TG}(t)]=0,
\ee
i.e., $\hat{\mathsf I}^{\rm TG}(t)$ is a single-particle dynamical invariant. Note that $\hat{\mathsf I}^{\rm TG}(0)= {\hat{H}^{\rm TG}(0)}$, and its spectrum is time independent.

\subsection{Commuting operator}
 {We now introduce the fermionic correlation kernel associated with the TG gas.} At equilibrium, summing over the $N$ occupied single-particle orbitals, one finds
\be\label{eq:trapCeq}
C^{\rm eq}[\ell(0)](x,y)\equiv\langle \hat{c}^\dagger(x)\hat{c}(y)\rangle=\sum_{k=0}^{N-1}\Phi_k(x,0)\Phi_k(y,0),
\ee
where $\ell(0)=\sqrt{2N/\omega_0}$ is the initial size of the cloud, and $\hat{c}^\dagger(x)$ denotes the operator that creates a fermion at position $x$ via Jordan-Wigner transformation. More generally, we denote by $C^{\rm eq}[\ell](x,y)$ the equilibrium correlation kernel of $N$ particles in a harmonic trap with characteristic length $\ell$. Using the scaling solution \eqref{eq:traporbitals}, the time-dependent kernel can then be written as (cf. eq.~\eqref{eq:Cdriven} for the gradient chain)
\be\label{eq:trapkernel}
C_t(x,y)=\exp\left[-\frac{\ir\dot b(t)}{2b(t)}(x^2-y^2)\right]\; C^{\rm eq}[\ell(t)](x,y).
\ee
Let us now consider the subsystem $A=[x_0,\infty)$. We can introduce the integral operator $\hat{C}_A$ associated to the kernel \eqref{eq:trapkernel}, satisfying the eigenvalue equation
\begin{equation}
    \label{eq:intK}
(\hat{C}_A(t)\phi_k)(x)=\int_A \dd y\,  C_t(x,y) \phi_k(y)=\zeta_k\, \phi_k(x).
\end{equation}
In terms of this operator, the single-particle EH can be obtained as
\begin{equation}
    \label{eq:HTGoperator}
    \hat{\mathsf{H}}_A^{\rm T}=\log (\hat{C}_A^{-1}-1).
\end{equation}

In analogy with the driven gradient chain, we introduce the phase transformation $ {D}_A(t)$, acting on single-particle wavefunctions as
\be\label{eq:trapPhase}
( {\hat D}_A(t)f)(x)=\exp\left[\frac{\ir\dot b(t)}{2b(t)}\hat x^2\right]f(x),
\ee
such that eq.~\eqref{eq:trapkernel} yields the transformation
\be\label{eq:trapcov}
 {\hat{C}_A(t)=\hat{D}_A^\dagger(t)\, \hat{C}_A^{\rm eq}[\ell(t)]\, \hat{D}_A(t)},
\ee
and similarly for the EH
\be
 \hat{\mathsf{H}}_A(t)= {\hat{D}}_A(t)\,  \hat{\mathsf{H}}_A^{\rm eq}[\ell(t)]\,  {\hat{D}}_A^\dagger(t).
\ee
Equivalently, the scaling transformation \eqref{eq:trapUnitary} relating the restricted operators to those of the initial trap, gives
\be
 {\hat{\mathsf{H}}}_A(t)=\hat{U}_t \,  {\hat{\mathsf{H}}}_{A/b(t)}(0)\, \hat{U}_t^\dagger.
\ee
These exact identities are the analogue of eq.~\eqref{eq:EHcovariance}. The main difference is that the dynamical phase is now quadratic in the spatial coordinate, rather than linear. In particular, the entanglement spectrum coincides with that of the initial trap evaluated at the rescaled entangling point $x_0/b(t)$. 

We now extend the construction of the commuting operator to the time-dependent problem. As shown in Ref.~\cite{Grunbaum-83,BE-24}, the equilibrium correlation kernel restricted to $A=[x_0,\infty)$ commutes with the second-order differential operator
\be\label{eq:trapD}
 {\hat{\mathsf T}}_{A}(0)=-\de_x[(x-x_0)\de_x]+(x-x_0)(\omega_0^2 x^2-2N\omega_0)=\{x-x_0, {\hat{H}}^{\rm TG}(0)-N\omega_0\},
\ee
where $\{A,B\}=AB+BA$ denotes the anticommutator. The operator $ {\hat{\mathsf T}_{A}}$ can thus be interpreted as a linear deformation of the equilibrium single-particle Hamiltonian, with a weight vanishing at the entangling point~\cite{BE-24}. As for the gradient chain, the out-of-equilibrium extension is obtained by applying the unitary transformation
\be\label{eq:trapDdriven}
\hat{\mathsf T}_{A}(t)=\hat{U}_t\ \hat{\mathsf T}_{A/b(t)}(0)\ \hat{U}_t^\dagger
\ee
or, explicitly,
\begin{align}
 {\hat{\mathsf T}}_{A}(t)
=&-(b(t)\de_x-\ir\dot b(t) x)\frac{x-x_0}{b(t)}(b(t)\de_x-\ir\dot b(t) x)+\frac{x-x_0}{b(t)}\left(\frac{\omega_0^2x^2}{b^2(t)}-2N\omega_0\right) \nonumber \\
=&\left\{\frac{x-x_0}{b(t)},\hat{\mathsf I}^{\rm TG}(t)-N\omega_0\right\},
\end{align}
Thus the commuting operator is a deformation of the dynamical invariant \eqref{eq:ELinvariant}, rather than the instantaneous Hamiltonian. This holds exactly for arbitrary driving protocols.

The analogy with the gradient chain can be made even more explicit. Denoting by $\hat{ \mathsf T}_A^{\rm eq}[\ell(t)]$ the commuting differential operator of an equilibrium harmonic trap with characteristic length $\ell(t)$ and frequency $\omega_0/b^2(t)$, the transformation \eqref{eq:trapDdriven} can also be written as
\be\label{eq:trapDcovariance}
\hat{\mathsf T}_A(t)=b(t)\,  {\hat{D}}_A(t)\, \hat{\mathsf T}_A^{\rm eq}[\ell(t)]\,  {\hat{D}}_A^\dagger(t).
\ee
Apart from the overall scale factor $b(t)$, which does not affect the commutation property, this is precisely the same relation found for the tridiagonal commuting operator of the driven gradient chain, eq.~\eqref{eq:Tdriven}. The single-particle operators $\hat{\mathsf H}_A(t), \hat{\mathsf I}_A(t)$ and $\hat{\mathsf T}_A(t)$ introduced above are related to their many-body counterparts $\hat{\mc H}_A(t), \hat{I}(t)$ and $\hat{\mc T}_A(t)$ through
\be
\hat{\mathcal H}_A(t) = \int_A \dd x\,\dd y\, \hat c^\dagger(x) \, \langle x|\hat{\mathsf H}_A(t)|y\rangle \, \hat c(y),
\ee
and similarly for the others. Here, $|x\rangle$ denotes a single-particle position state and $\hat c(x)$ is the fermionic field introduced above. As usual, the EH is defined up to an additive constant.

\subsection{Entanglement Hamiltonian}
We finally consider the EH of the time-dependent TG gas. As discussed in Ref.~\cite{RBD-19}, the local Fermi points \eqref{eq:trapFermiPoints} determine the fluid (or drift) velocity and the Fermi velocity relative to the fluid,
\be
v_{\rm d}(x,t)=\frac{\dot b(t)}{b(t)}x,\qquad v_{\rm r}(x,t)=\frac{p_+(x,t)-p_-(x,t)}{2}=\frac{2N}{\ell(t)}\sin q(x,t).
\ee
The effective metric \eqref{eq:trapMetric} can then be written as
\be
\dd s^2=(\dd x-v_{\rm d}\dd t)^2-v_{\rm r}^2\dd t^2.
\ee
As for the gradient chain, the fluctuating region is mapped onto the fixed strip $0<q<\pi$. For the subsystem $A=[x_0,\infty)$, the entangling point is then mapped to $q_0(t)=\arccos[x_0/\ell(t)]$. We can therefore apply the conformal mapping to the annulus derived in Sec.~\ref{sec:cft}, without repeating the calculation. The EH in the strip coordinates takes the form
\be\label{eq:trapCFT}
\hat{\mc H}_A^{\rm CFT}(t)=2\pi\int_0^{q_0(t)}\dd q\,\frac{\cos q-\cos q_0(t)}{\sin q_0(t)}\left[T(q, {\eta}(t))+\bar T(q, {\eta}(t))\right],
\ee
where $T$ and $\bar T$ denote the chiral components of the stress tensor, evaluated at the same conformal time.

We now return to the physical coordinate $x=\ell(t)\cos q$. The chiral fields are defined by expanding the fermionic operators around the evolving Fermi points, as in eq.~\eqref{eq:DiracExpansion}. At fixed time, their normalization in the strip coordinates is $\hat\chi_\pm(q, {\eta})=\sqrt{\ell(t)\sin q}\,\hat\psi_\pm(x,t)$. Consequently, the stress tensor transforms as
\be
T(q, {\eta})+\bar T(q, {\eta})=\ell^2(t)\sin^2q\,T_{00}(x,t),
\ee
up to terms proportional to the identity. Using $\dd q=-\dd x/[\ell(t)\sin q]$, we finally obtain
\be\label{eq:trapBWlocal}
\hat{\mc H}_A^{\rm CFT}(t)=2\pi\int_{x_0}^{\ell(t)}\dd x\,(x-x_0)\frac{v_{\rm r}(x,t)}{v_{\rm r}(x_0,t)}T_{00}(x,t),
\ee
where $ {v_r(x,t)T_{00}}$ is the energy density of the Dirac fields defined relative to the time-dependent Fermi points. The result has the same local Bisognano-Wichmann structure as for the driven gradient chain~\eqref{eq:EHCFT}.  We can finally compare the CFT prediction with the commuting differential operator obtained in the previous subsection. From eq.~\eqref{eq:trapDdriven}, its local single-particle dispersion reads
\be\label{eq:trapTdispersionDriven}
\varepsilon_{\mc T}(x,p,t)=\frac{x-x_0}{b(t)}\left[\left(b(t)p-\dot b(t)x\right)^2-b^2(t)v_{\rm r}^2(x,t)\right].
\ee
Evaluating this expression at the local Fermi points, we find
\be
\varepsilon_{\mc T}(x,p_\pm,t)=0,\qquad \de_p\varepsilon_{\mc T}(x,p,t)\Big|_{p=p_\pm}=\pm2b(t)(x-x_0)v_{\rm r}(x,t).
\ee
As in the gradient chain, the vanishing of the dispersion at the Fermi points removes the leading density contributions, while the opposite derivatives fix the coefficients of the chiral energy densities. Expanding around $p_\pm(x,t)$, we obtain
\be\label{eq:trapTcontinuumDriven}
\hat{\mc T}_A(t)\simeq2b(t)\int_{x_0}^{\ell(t)}\dd x\,(x-x_0)v_{\rm r}(x,t)T_{00}(x,t).
\ee
Comparing with the CFT result \eqref{eq:trapBWlocal}, we recover
\be\label{eq:trapBW}
\hat{\mc H}_A^{\rm CFT}(t)\simeq\frac{\pi}{b(t)v_{\rm r}(x_0,t)}\,\hat{\mc T}_A(t)=\frac{\pi\,\hat{\cal T}_A(t)}{ {v_F^{\rm eq,TG}[x_0/b(t);\ell(0)]}}.
\ee
 {Here, $v_F^{\rm eq,TG}(x;\ell)=2N/\ell\sqrt{1-x^2/\ell^2}$ is the local Fermi velocity of the gas in a trap of size $\ell$.}
This agrees with the equilibrium result of Ref.~\cite{BE-24} at $t=0$, and extends it to arbitrary driving protocols. 
\begin{figure}[t]
    \centering
   {\small {\bf(a)}\hspace{4cm}{\bf(b)}}
\includegraphics[width=\textwidth]{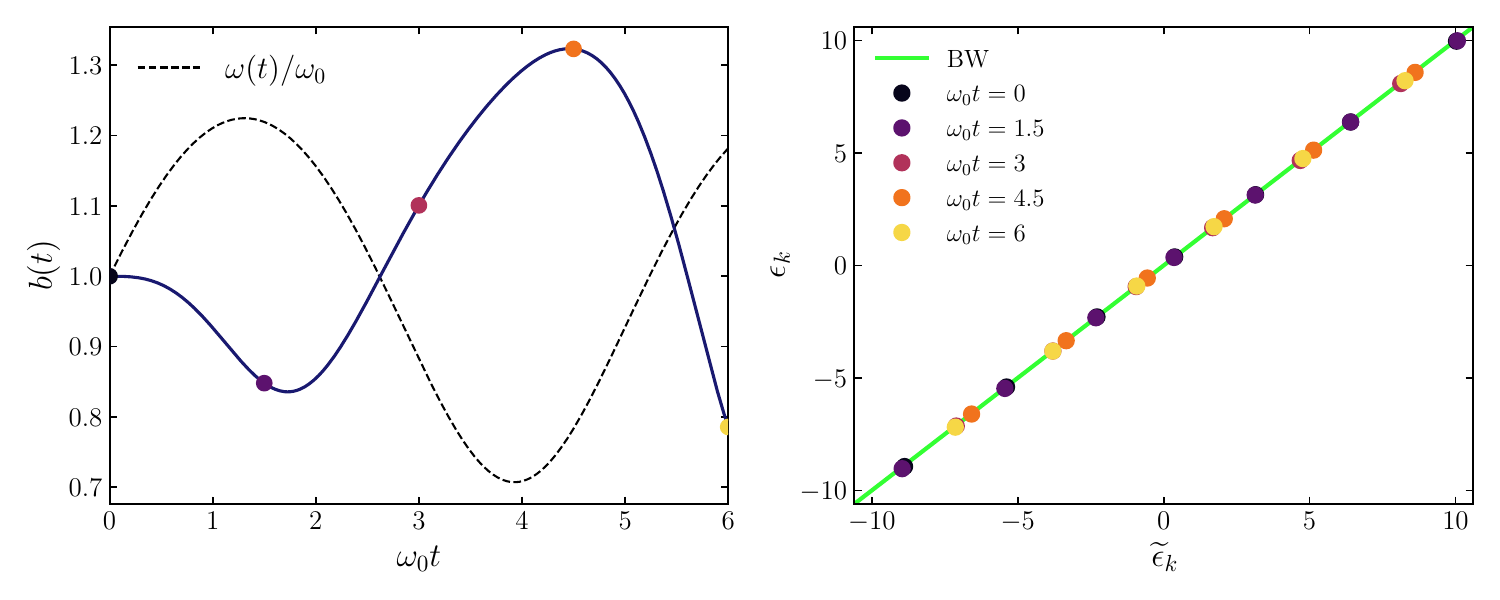}
    \caption{ Numerical comparison between the EH spectrum of the TG gas and the continuum prediction, for a periodically driven harmonic trap with $\omega^2(t)=\omega_0^2[1+0.5\sin(\Omega\omega_0 t)]$. We consider $N=40$ particles, $\omega_0=1$, $\Omega=1.2$, and a bipartition $A=[x_0,\infty)$ with $x_0=2$. {\bf(a)}~Time evolution of the trap frequency $\omega(t)$ and the scaling factor $b(t)$ obtained from the numerical solution of the Ermakov-Pinney equation~\eqref{eq:Ermakov}. The symbols indicate the times selected for the spectral comparison. {\bf(b)}~Single-particle entanglement energies $\epsilon_k$ obtained from the exact time-dependent correlation kernel, compared with the rescaled eigenvalues $\widetilde\epsilon_k=\pi\lambda_k/[b(t)v_r(x_0,t)]$ of the commuting operator, at different times. Only levels with $|\epsilon_k|\leq 10$ are shown. The solid line indicates $\epsilon_k=\widetilde\epsilon_k$, as predicted by \eqref{eq:trapBW}.
}
    \label{fig:TG_EH_check}
\end{figure}

To illustrate these results, we consider a representative periodic modulation of the harmonic confinement, similarly to the driven gradient chain. The corresponding scaling factor $b(t)$ is obtained by numerically solving the Ermakov-Pinney equation~\eqref{eq:Ermakov}, and is shown in Fig.~\ref{fig:TG_EH_check}{\bf(a)}. As a complementary numerical check, rather than reconstructing the EH directly from its equilibrium counterpart, we compute its spectrum from the time-dependent correlation kernel constructed using the exact evolved single-particle wavefunctions~\eqref{eq:traporbitals}. In practice, we diagonalize the $N\times N$ matrix
\be
O_{mn}(t)=\int_{x_0}^\infty \dd x\,\Phi_m^*(x,t)\Phi_n(x,t),
\ee
whose eigenvalues $\zeta_k$ coincide with the nonzero eigenvalues of the reduced correlation kernel. The corresponding single-particle entanglement energies are $\epsilon_k=\log[(1-\zeta_k)/\zeta_k]$. We compare them with the rescaled eigenvalues $\widetilde\epsilon_k=\pi\lambda_k/[b(t)v_r(x_0,t)]$, where $\lambda_k$ are the eigenvalues of the commuting operator $\mathsf T_A(t)$, as predicted by eq.~\eqref{eq:trapBW}.  The eigenvalues $\lambda_k$ of the commuting operator are obtained using the dual tridiagonal representation discussed in Ref.~\cite{BE-24} for the equilibrium case, together with eq.~\eqref{eq:trapDdriven}. The comparison is shown in Fig.~\ref{fig:TG_EH_check}{\bf(b)}. We observe excellent agreement in the low-energy entanglement sector, with deviations becoming more pronounced at higher entanglement energies, as expected beyond the low-energy approximation we consider.

\section{Conclusions}\label{sec:discussion}
In this work, we have studied the entanglement Hamiltonian of one-dimensional free-fermion systems evolving under time-dependent external potentials, focusing on models exhibiting self-similar dynamics. For the driven gradient chain, we obtained a local expression for the EH in the hydrodynamic limit using a CFT description in isothermal coordinates. We also showed that a Bisognano--Wichmann deformation of a dynamical invariant yields an exact tridiagonal operator commuting with the single-particle EH at arbitrary times. In Sec.~\ref{sec:trap}, an analogous construction was obtained for the Tonks--Girardeau gas in a time-dependent harmonic trap. In both cases, the continuum predictions were compared with exact numerical calculations, finding good agreement in the low-energy sector.

Our out-of-equilibrium construction can be extended to other inhomogeneous free-fermion models. In particular, it would be interesting to investigate the out-of-equilibrium counterparts of the systems studied in Ref.~\cite{BBEPV-25}, where commuting operators can be constructed using the properties of orthogonal polynomials. We expect a similar relation to hold for the out-of-equilibrium case in terms of dynamical invariants.

Another natural direction is to go beyond self-similar dynamics and consider generic trap quenches in inhomogeneous free-fermionic models. In this case, one may construct isothermal coordinates directly from the hydrodynamic evolution of the Fermi points~\cite{RS-toapp}, thus combining the CFT approach developed here with quantum generalized hydrodynamics~\cite{RCDD-20,SKCD-21,RCDD-22, SK-23, SRCD-23}. This would allow us to investigate the EH in more general nonequilibrium settings, for which an exact scaling solution is not available.

\vspace{.75cm}
\emph{Acknowledgements.}~---~SS acknowledges F. Rottoli and P. Calabrese for previous collaboration on related topics, and P. Ruggiero for insightful discussions and ongoing related work on the construction of isothermal coordinates. This research was funded in part by the Austrian Science Fund (FWF) Grant-DOI: 10.55776/PAT3563424. SS acknowledges support from the MSCA Grant No.~101103348 (GENESYS), and from UK Research and Innovation under the Horizon Europe Guarantee, Advanced Grant Scheme, Grant No.~EP/Z534304/1. RB is supported by the HUN-REN Welcome Home and Foreign Researcher Recruitment Programme 2023. Views and opinions expressed are those of the authors only and do not necessarily reflect those of the European Union or the European Research Council Executive Agency. Neither the European Union nor the granting authority can be held responsible for them.

\section*{References}
\bibliographystyle{iopart-num}
\bibliography{references_v2}

\providecommand{\newblock}{}
\begin{thebibliography}{10}
\expandafter\ifx\csname url\endcsname\relax
  \def\url#1{{\tt #1}}\fi
\expandafter\ifx\csname urlprefix\endcsname\relax\def\urlprefix{URL }\fi
\providecommand{\eprint}[2][]{\url{#2}}

\bibitem{DEFV-22}
Dalmonte M, Eisler V, Falconi M and Vermersch B 2022 {\em
  \href{https://doi.org/10.1002/andp.202200064}{Ann. Phys. (Berlin)}\/} {\bf
  534} 2200064

\bibitem{DVZ-18}
Dalmonte M, Vermersch B and Zoller P 2018 {\em
  \href{https://doi.org/10.1038/s41567-018-0151-7}{Nat. Phys.}\/} {\bf 14}
  827--831

\bibitem{KVEVZ-21}
Kokail C, van Bijnen R, Elben A, Vermersch B and Zoller P 2021 {\em
  \href{https://doi.org/10.1038/s41567-021-01260-w}{Nat. Phys.}\/} {\bf 17}
  936--942

\bibitem{Joshi-23}
Joshi M~K, Kokail C, van Bijnen R, Kranzl F, Zache T~V, Blatt R, Roos C~F and
  Zoller P 2023 {\em
  \href{https://doi.org/10.1038/s41586-023-06768-0}{Nature}\/} {\bf 624}
  539--544

\bibitem{BW-75}
Bisognano J~J and Wichmann E~H 1975 {\em
  \href{https://doi.org/10.1063/1.522605}{J. Math. Phys.}\/} {\bf 16} 985--1007

\bibitem{BW-76}
Bisognano J~J and Wichmann E~H 1976 {\em
  \href{https://doi.org/10.1063/1.522898}{J. Math. Phys.}\/} {\bf 17} 303--321

\bibitem{CT-16}
Cardy J and Tonni E 2016 {\em
  \href{https://doi.org/10.1088/1742-5468/2016/12/123103}{J. Stat. Mech.}\/}
  {\bf 2016} 123103

\bibitem{DSVC-17}
Dubail J, St{\'e}phan J~M, Viti J and Calabrese P 2017 {\em
  \href{https://doi.org/10.21468/SciPostPhys.2.1.002}{SciPost Phys.}\/} {\bf 2}
  002

\bibitem{TRLS-18}
Tonni E, Rodr{\'i}guez-Laguna J and Sierra G 2018 {\em
  \href{https://doi.org/10.1088/1742-5468/aab67d}{J. Stat. Mech.}\/} {\bf 2018}
  043105

\bibitem{BE-24}
Bonsignori R and Eisler V 2024 {\em
  \href{https://doi.org/10.1088/1751-8121/ad5501}{J. Phys. A: Math. Theor.}\/}
  {\bf 57} 275001

\bibitem{ETP-19}
Eisler V, Tonni E and Peschel I 2019 {\em
  \href{https://doi.org/10.1088/1742-5468/ab1f0e}{J. Stat. Mech.}\/} {\bf 2019}
  073101

\bibitem{RRC-25}
Rottoli F, Rylands C and Calabrese P 2025 {\em
  \href{https://doi.org/10.1103/PhysRevB.111.L140302}{Phys. Rev. B}\/} {\bf
  111} L140302

\bibitem{TRC-25}
Travaglino R, Rylands C and Calabrese P 2025 {\em
  \href{https://doi.org/10.1088/1742-5468/adb7d3}{J. Stat. Mech.}\/} {\bf 2025}
  033102

\bibitem{BE-26}
Bonsignori R and Eisler V 2026 {\em
  \href{https://doi.org/10.1007/JHEP02(2026)232}{JHEP}\/} {\bf 2026} 232

\bibitem{RSC-22}
Rottoli F, Scopa S and Calabrese P 2022 {\em
  \href{https://doi.org/10.1088/1742-5468/ac72a1}{J. Stat. Mech.}\/} {\bf 2022}
  063103

\bibitem{MinguzziGangardt2005}
Minguzzi A and Gangardt D~M 2005 {\em
  \href{https://doi.org/10.1103/PhysRevLett.94.240404}{Phys. Rev. Lett.}\/}
  {\bf 94} 240404

\bibitem{Vicari-12}
Vicari E 2012 {\em \href{https://doi.org/10.1103/PhysRevA.85.062324}{Phys. Rev.
  A}\/} {\bf 85} 062324

\bibitem{SK-17}
Scopa S and Karevski D 2017 {\em
  \href{https://doi.org/10.1088/1751-8121/aa890f}{J. Phys. A: Math. Theor.}\/}
  {\bf 50} 425301

\bibitem{SUK-18}
Scopa S, Unterberger J and Karevski D 2018 {\em
  \href{https://doi.org/10.1088/1751-8121/aab8a5}{J. Phys. A: Math. Theor.}\/}
  {\bf 51} 185001

\bibitem{RBD-19}
Ruggiero P, Brun Y and Dubail J 2019 {\em
  \href{https://doi.org/10.21468/SciPostPhys.6.4.051}{SciPost Phys.}\/} {\bf 6}
  051

\bibitem{EIP-09}
Eisler V, Igl{\'o}i F and Peschel I 2009 {\em
  \href{https://doi.org/10.1088/1742-5468/2009/02/P02011}{J. Stat. Mech.}\/}
  {\bf 2009} P02011

\bibitem{EB-17}
Eisler V and Bauernfeind D 2017 {\em
  \href{https://doi.org/10.1103/PhysRevB.96.174301}{Phys. Rev. B}\/} {\bf 96}
  174301

\bibitem{CVCG-23}
Capizzi L, Vanoni C, Calabrese P and Gambassi A 2023 {\em
  \href{https://doi.org/10.1088/1742-5468/ace3b4}{J. Stat. Mech.}\/} {\bf 2023}
  073104

\bibitem{EBS-26}
Eisler V, Bonsignori R and Scopa S 2026 {\em
  \href{https://doi.org/10.1209/0295-5075/ae34e4}{EPL}\/} {\bf 153} 11003

\bibitem{ADSV-16}
Allegra N, Dubail J, St{\'e}phan J~M and Viti J 2016 {\em
  \href{https://doi.org/10.1088/1742-5468/2016/05/053108}{J. Stat. Mech.}\/}
  {\bf 2016} 053108

\bibitem{Peschel-04}
Peschel I 2004 {\em \href{https://doi.org/10.1088/1742-5468/2004/06/P06004}{J.
  Stat. Mech.}\/} {\bf 2004} P06004

\bibitem{EP-13}
Eisler V and Peschel I 2013 {\em
  \href{https://doi.org/10.1088/1742-5468/2013/04/P04028}{J. Stat. Mech.}\/}
  {\bf 2013} P04028

\bibitem{EP-17}
Eisler V and Peschel I 2017 {\em
  \href{https://doi.org/10.1088/1751-8121/aa76b5}{J. Phys. A: Math. Theor.}\/}
  {\bf 50} 284003

\bibitem{CNV-19}
Cramp{\'e} N, Nepomechie R~I and Vinet L 2019 {\em
  \href{https://doi.org/10.1088/1742-5468/ab3787}{J. Stat. Mech.}\/} {\bf 2019}
  093101

\bibitem{BBEPV-25}
Bernard P~A, Bonsignori R, Eisler V, Parez G and Vinet L 2025 {\em
  \href{https://doi.org/10.1016/j.nuclphysb.2025.117185}{Nucl. Phys. B}\/} {\bf
  1020} 117185

\bibitem{Smith1971}
Smith E~R 1971 {\em
  \href{https://doi.org/10.1016/0031-8914(71)90075-9}{Physica}\/} {\bf 53}
  289--303

\bibitem{MSaitoh1973}
Saitoh M 1973 {\em \href{https://doi.org/10.1088/0022-3719/6/22/011}{J. Phys.
  C: Solid State Phys.}\/} {\bf 6} 3255--3267

\bibitem{Pes-03}
Peschel I 2003 {\em \href{https://doi.org/10.1088/0305-4470/36/14/101}{J. Phys.
  A: Math. Gen.}\/} {\bf 36} L205

\bibitem{SKCD-21}
Scopa S, Krajenbrink A, Calabrese P and Dubail J 2021 {\em
  \href{https://doi.org/10.1088/1751-8121/ac20ee}{J. Phys. A: Math. Theor.}\/}
  {\bf 54} 404002

\bibitem{SK-23}
Scopa S and Karevski D 2023 {\em
  \href{https://doi.org/10.1140/epjs/s11734-023-00845-1}{Eur. Phys. J. Spec.
  Top.}\/} {\bf 232} 1763--1781

\bibitem{Essler-23}
Essler F~H~L 2023 {\em
  \href{https://doi.org/10.1016/j.physa.2022.127572}{Physica A}\/} {\bf 631}
  127572

\bibitem{SRCD-23}
Scopa S, Ruggiero P, Calabrese P and Dubail J 2023 {\em
  \href{https://doi.org/10.1103/PhysRevA.108.013324}{Phys. Rev. A}\/} {\bf 108}
  013324

\bibitem{BOO-00}
Borodin A, Okounkov A and Olshanski G 2000 {\em
  \href{https://doi.org/10.1090/S0894-0347-00-00337-4}{J. Am. Math. Soc.}\/}
  {\bf 13} 481--515

\bibitem{LR-69}
Lewis Jr H~R and Riesenfeld W~B 1969 {\em
  \href{https://doi.org/10.1063/1.1664991}{J. Math. Phys.}\/} {\bf 10}
  1458--1473

\bibitem{GP-17}
Gritsev V and Polkovnikov A 2017 {\em
  \href{https://doi.org/10.21468/SciPostPhys.2.3.021}{SciPost Phys.}\/} {\bf 2}
  021

\bibitem{VIR-17}
Vidmar L, Iyer D and Rigol M 2017 {\em
  \href{https://doi.org/10.1103/PhysRevX.7.021012}{Phys. Rev. X}\/} {\bf 7}
  021012

\bibitem{MV-22}
Minguzzi A and Vignolo P 2022 {\em \href{https://doi.org/10.1116/5.0077423}{AVS
  Quantum Sci.}\/} {\bf 4} 027102

\bibitem{Girardeau-60}
Girardeau M 1960 {\em \href{https://doi.org/10.1063/1.1703687}{J. Math.
  Phys.}\/} {\bf 1} 516--523

\bibitem{CMV-11}
Calabrese P, Mintchev M and Vicari E 2011 {\em
  \href{https://doi.org/10.1103/PhysRevLett.107.020601}{Phys. Rev. Lett.}\/}
  {\bf 107} 020601

\bibitem{Lewis-67}
Lewis Jr H~R 1967 {\em \href{https://doi.org/10.1103/PhysRevLett.18.510}{Phys.
  Rev. Lett.}\/} {\bf 18} 510--512

\bibitem{Lewis-68}
Lewis Jr H~R 1968 {\em \href{https://doi.org/10.1063/1.1664532}{J. Math.
  Phys.}\/} {\bf 9} 1976--1986

\bibitem{Ermakov1880}
Ermakov V~P 1880 {\em Univ. Izv. Kiev\/} {\bf 20} 1

\bibitem{Pinney-50}
Pinney E 1950 {\em
  \href{https://doi.org/10.1090/S0002-9939-1950-0037979-4}{Proc. Am. Math.
  Soc.}\/} {\bf 1} 681

\bibitem{EliezerGray1976}
Eliezer C~J and Gray A 1976 {\em \href{https://doi.org/10.1137/0130043}{SIAM J.
  Appl. Math.}\/} {\bf 30} 463--468

\bibitem{LL-82}
Lewis Jr H~R and Leach P~G~L 1982 {\em
  \href{https://doi.org/10.1063/1.525329}{J. Math. Phys.}\/} {\bf 23}
  2371--2374

\bibitem{Grunbaum-83}
Gr{\"u}nbaum F~A 1983 {\em
  \href{https://doi.org/10.1016/0022-247X(83)90123-3}{J. Math. Anal. Appl.}\/}
  {\bf 95} 491--500

\bibitem{RS-toapp}
Ruggiero P and Scopa S in preparation

\bibitem{RCDD-20}
Ruggiero P, Calabrese P, Doyon B and Dubail J 2020 {\em
  \href{https://doi.org/10.1103/PhysRevLett.124.140603}{Phys. Rev. Lett.}\/}
  {\bf 124} 140603

\bibitem{RCDD-22}
Ruggiero P, Calabrese P, Doyon B and Dubail J 2022 {\em
  \href{https://doi.org/10.1088/1751-8121/ac3d68}{J. Phys. A: Math. Theor.}\/}
  {\bf 55} 024003

\end{thebibliography}
\end{document}